\pdfoutput=1 
\documentclass{optica-article}

\journal{opticajournal} 
\articletype{Research Article}

\usepackage{lineno}
\usepackage{xcolor}
\usepackage{amsmath}

\begin{document}

\title{Overcoming Coherent Rayleigh Speckle Limitations for Resolution Beyond the Sparrow Criterion}

\author{Mark~Bashkansky,\authormark{1,*} Hannah~T.~Aly,\authormark{2} Andrew~C.R.~Pipino,\authormark{3,4} Adam~T.~Black,\authormark{1} and J.~Reintjes\authormark{4}}

\address{\authormark{1}U.S. Naval Research Laboratory, 4555 Overlook Ave SW, Washington, DC 20375, USA}
\address{\authormark{2}University of Illinois Urbana-Champaign, Urbana, IL 61801, USA}
\address{\authormark{3}Envisioneering, Inc., 5904 Richmond Hwy, Alexandria, VA 22303, USA}
\address{\authormark{4}Amentum Technologies, Hanover MD 21076, USA}

\email{\authormark{*}{mark.bashkansky.civ@us.navy.mil}} 

\begin{abstract*}
We present analytical, numerical, and experimental results showing superresolution below the Rayleigh and Sparrow limits in images of nonluminous objects illuminated with beams that have various forms of randomly varying spatial distributions. Our results show that, for coherent speckle illumination with Rayleigh statistics in the small delta-correlated regime, enhancement of only the contrast can be achieved for features with spacing greater than the Sparrow limit, but true enhancement of spatial resolution in the reconstructed images is not achieved. We show further that enhancement of resolution below both the Rayleigh and Sparrow limits can be achieved using coherent illumination with structured beams that do not obey Rayleigh statistics. In particular, we demonstrate that the use of coherent illumination with random arrays of sparse spots coupled with analysis using the sixth moment of superresolution optical fluctuation imaging (SOFI) can provide resolution enhancement of approximately $2.2\times$ below the Rayleigh limit and $1.8\times$ below the Sparrow limit. The measured improvement in the Rayleigh limit is approximately consistent with theoretically derived $1/\sqrt{N}$ scaling, which is a factor of $2.4$ for the sixth moment.
\end{abstract*}


\section{Introduction}
We study superresolution imaging of non-luminous objects using active coherent illumination with beams that have various forms of randomly varying spatial distributions in the small delta-correlated regime and various post-processing modalities to reconstruct the image with improved resolution. Superresolution imaging with speckle has been studied in various contexts. The biological community has successfully used SOFI to improve delineation of biological structures \cite{Dertinger2009,Kim2015}. In these studies, the sample is infused with fluorophores or quantum dots that attach to locations on the biological structures. When the system is configured so that individual fluorophores or dots fluoresce statistically independently, SOFI techniques have been used to improve delineation of biological structures such as an $\alpha$-tubulin network of a 3T3 fibroblast cell \cite{Dertinger2009} or bovine endothelial cells \cite{Kim2015}. The astronomical community has used speckle imaging techniques to distinguish binary stars \cite{Horch2009}.

A characteristic of these biological and astronomical applications is that the objects are self-luminous, emitting incoherent, statistically uncorrelated radiation. In many applications, it is desirable to improve the resolution of images of non-luminous objects beyond the limit imposed by the numerical aperture (NA) of the imaging system. For these applications, active speckle illumination is commonly studied along with statistical post-processing. The dominant source of speckle illumination for proof-of-principle laboratory demonstrations has been laser illumination of a rotating ground glass \cite{Li2019,Wang2015,Oh2013}. The object is then imaged in transmission or reflection with an imaging system with an NA chosen to deliberately broaden the point spread function (PSF) relative to the mean speckle size.

In discussing superresolution in optical imaging, it is important to establish a baseline against which any claimed enhancements can be compared, as several classical limits to resolution are in use (see Ref.~\cite{denDekker1997}). It is helpful to define the image contrast $\eta = 1-J_{\mathrm{dip}}/J_\mathrm{peak}$, where, for two points sources with equal intensity, $J_\mathrm{peak}$ is the image intensity peak centered on each source, and $J_\mathrm{dip}$ is the image intensity at the central dip between sources. At the Rayleigh limit for two incoherent point sources, the center of the point spread function (PSF) of the image of one source is at the first minimum of the PSF in the image of the second source, and the resulting image has $\eta=0.25$ for a circular aperture. On the other hand, at the Sparrow limit, which occurs for point sources spaced by 78\% of the Rayleigh limit spacing, the intensity distribution of the image of two incoherent point sources has a zero second derivative at the center and $\eta=0$ in conventional direct incoherent imaging. 

A key conclusion of the present work is that imaging methods that increase $\eta$ do not necessarily improve resolution. Studies that examine the visibility of a single set of features at a fixed separation and NA, such as those presented in Ref.~\cite{Li2019}, are able to demonstrate improved contrast for feature separations larger than the Sparrow limit, but do not unambiguously establish enhanced resolution. To accomplish the latter, it is necessary to examine images of object features with varying separation ranging from conventionally resolved (greater than the Rayleigh limit) to unresolved (below the Sparrow limit). One method of doing so is to examine images of multiple sets of elements in a resolution chart, such as the USAF-1951 resolution chart used in our investigations. By comparing images of multiple sets of bars in the resolution chart with different bar spacings, it is possible to differentiate procedures that provide genuine enhancement of resolution from those that do not.

In this work, we perform theoretical analysis, numerical modeling, and experimentation to distinguish imaging approaches that provide true resolution enhancement from those that only increase image contrast. We confirm theoretically that the use of higher-order SOFI moments to process images obtained with incoherent Rayleigh speckle in the small delta-correlated regime does indeed result in reconstructed images with a narrowed effective PSF, and hence enhanced resolution, as has been pointed out previously in the literature \cite{Lowenthal1970,Tur1982,GoodmanSpeckle,GoodmanStatOptics}. We then demonstrate that the use of higher-order SOFI moments with images obtained using coherent Rayleigh speckle in the small delta-correlated regime, such as that obtained with a laser and a ground glass, does not produce reconstructed images with a narrowed PSF; rather, it produces reconstructed images that are formed by raising the incoherent, blurred image to the power of the SOFI moment being used, enhancing image contrast but not resolution. We finally demonstrate, experimentally and theoretically, that the use of certain coherent illumination patterns that do not obey Rayleigh statistics can indeed provide reconstructed images with enhanced resolution beyond the Sparrow limit and a narrowed effective PSF.

\section{Theoretical Analysis}
We have performed a detailed theoretical analysis using both intensity image transport integrals, which would be appropriate for the polychromatic emission of fluorophores or quantum dots, and transport integrals with the complex fields, which is appropriate for the laser-generated speckle, combined with various SOFI moments (see Suplement 1). In what follows, we use the term ``incoherent imaging" to describe theoretical result with intensity transport integrals and ``coherent imaging" to describe results with complex field transport integrals.

The SOFI technique proceeds by recording a sequence of $N$ low-resolution images, each produced using a different illuminating speckle pattern, on a CCD camera with an exposure time short enough to ``freeze'' the speckle and a frame rate chosen to ensure statistical independence between consecutive speckle patterns. The resulting $N$ frames form an ensemble that is subjected to the various SOFI operations. It has been shown that the speckle patterns generated with ground glass have Gaussian field statistics and follow a negative exponential intensity probability distribution function (PDF) \cite{Kuusela2017}:
\begin{equation}
p(I) = \langle I \rangle^{-1} \exp\left(-\frac{I}{\langle I \rangle}\right),
\label{eq:rayleigh_dist}
\end{equation}
termed a Rayleigh distribution. The contrast of the Rayleigh distribution, defined as $C = \sigma_I / \langle I \rangle$,
where $\langle I \rangle$ is the average intensity and $\sigma_I$ is the standard deviation of $I$, is equal to unity \cite{GoodmanStatOptics}.

One of the central issues we will consider in this paper is the effect of coherent versus incoherent radiation on the transport of the image from the object to the camera. For simplicity, in this paper we show equations in one dimension. For incoherent image transport, appropriate for biological fluorescence studies, for a single frame the intensity distribution of the image at the camera is described by
\begin{equation}
J_{\text{incoh}}(x) = \int dx' \, I(x') |t(x')|^2 |h(x - x')|^2,
\label{eq:incoherent_transport}
\end{equation}
where $J_{\text{incoh}}(x)$ is the recorded intensity in the image plane, $I(x')$ is the distribution of illumination intensity in the object plane, $t(x')$ is the field transmission factor of the object at position $x'$, and $h(x)$ is the field point spread function (PSF). The corresponding intensity in the image plane for coherent image transport, applicable to active speckle illumination with laser-generated speckle, is
\begin{equation}
J_{\text{coh}}(x) = \left| \int dx' \, u(x') t(x') h(x - x') \right|^2,
\label{eq:coherent_transport}
\end{equation}
where $u(x')$ is the complex field amplitude of the illuminating radiation at position $x'$. The transition from Eq.~\ref{eq:coherent_transport} to Eq.~\ref{eq:incoherent_transport} is described in Ref.~\cite{GoodmanFourier}. There, it is shown that Eq.~\ref{eq:coherent_transport} transforms into Eq.~\ref{eq:incoherent_transport} when the random fields of incoherent light are averaged over time in the detector.

When incoherent image transport is used, the speckles under the resolution blur given by $h(x)$ combine at the intensity level and Eq.~\ref{eq:incoherent_transport} is applicable for the image intensity. When averaged over $N$ frames in the ensemble, Eq.~\ref{eq:incoherent_transport} becomes
\begin{equation}
\langle J_{\text{incoh}}(x) \rangle = \int dx' \, \langle I(x') \rangle |t(x')|^2 |h(x - x')|^2,
\label{eq:incoh_avg}
\end{equation}
where
\begin{equation}
I(x') = |u(x')|^2,
\label{eq:intensity_field}
\end{equation}
and $\langle \cdots \rangle$ denotes an ensemble average taken over the set of frames at a given pixel in the image plane.

When laser-generated speckle is used, Eq.~\ref{eq:coherent_transport} applies. Averaging over $N$ frames in the ensemble gives
\begin{align}
\langle J_{\text{coh}}(x) \rangle &= \int dx' \, t(x') h(x - x') \int dx'' \, t^*(x'') h^*(x - x'') \left\langle u(x') u^*(x'') \right\rangle.
\label{eq:coh_avg_b}
\end{align}
In the limit of small, delta-correlated speckle with Rayleigh statistics, we may write
\begin{equation}
\left\langle u(x') u^*(x'') \right\rangle = \langle |u(x')|^2 \rangle \delta(x' - x''),
\label{eq:delta_corr}
\end{equation}
and Eq.~\ref{eq:coh_avg_b} for the average first-order intensity with coherent speckle becomes identical to that for incoherent speckle:
\begin{equation}
\langle J_{\text{coh}}(x) \rangle = \int dx' \, \langle |u(x')|^2 \rangle |t(x')|^2 |h(x - x')|^2.
\label{eq:coh_first_order}
\end{equation}
Therefore, when imaging speckle-illuminated objects in first order, we expect no difference between coherent and incoherent speckle.

By contrast, in SOFI analysis, the reconstructed image intensity distribution is developed as the spatial distribution of the $n^{\text{th}}$-order moments (or cumulants) of the correlation fluctuations taken over the ensemble set of frames. The $n^{\text{th}}$-order intensity fluctuation correlation is given by
\begin{equation}
\Delta G_n(x) = \langle [J(x) - \langle J(x) \rangle]^n \rangle.
\label{eq:sofi_moment_def}
\end{equation}
In the limit of small delta-correlated speckle, the reconstructed image intensity distribution from the $n^{\text{th}}$-order fluctuation correlation for incoherent illumination is
\begin{equation}
J_{\text{incoh}}^{(n)}(x) = \Delta G_{\text{incoh}}^{(n)}(x) \propto \int dx' \, \langle I(x')^n \rangle |t(x')|^{2n} |h(x - x')|^{2n},
\label{eq:incoh_nth_order}
\end{equation}
where $J_{\text{incoh}}^{(n)}(x)$ is the $n^{\text{th}}$-order reconstructed image value at position $x$ in the image plane, and $t$ and $h$ are as defined previously. We note that the $n^{\text{th}}$-order SOFI moment produces an image pattern corresponding to the transmitted average intensity at the object raised to the $n^{\text{th}}$ power convolved with the intensity PSF raised to the $n^{\text{th}}$ power, $|h(x)|^{2n}$. Since the intensity PSF is a peaked function, raising it to the $n^{\text{th}}$ power effectively narrows the effective PSF by a factor of $\sqrt{n}$, resulting in genuinely improved spatial resolution.

The corresponding expression for coherent Rayleigh speckle, appropriate for laser-generated speckle illumination, is
\begin{equation}
J_{\text{coh}}^{(n)}(x) = \Delta G_{\text{coh}}^{(n)}(x) \propto \left[ \int dx' \, \langle I(x') \rangle |t(x')|^2 |h(x - x')|^2 \right]^n.
\label{eq:coh_nth_order}
\end{equation}
Here, the reconstructed image for the $n^{\text{th}}$ SOFI moment using coherent Rayleigh illumination is equivalent to the blurred first-order direct incoherent image raised to the power of $n$. This approach can increase image contrast for features separated by distances comparable to the Rayleigh limit, but it cannot increase true resolution of features spaced by the Sparrow limit or smaller, as pointed out in Refs.~\cite{Pearlman2010,Mouradian2011}.

\section{Numerical Modeling}

\begin{figure}[htbp]
\centering
\begin{minipage}[t]{0.48\linewidth}
\raggedright \textbf{(a)}\\[0.2em]
\includegraphics[width=\linewidth]{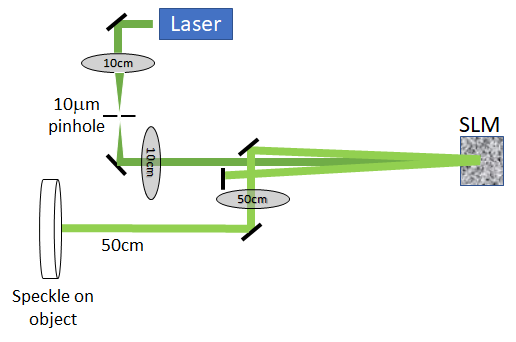}
\end{minipage}\hfill
\begin{minipage}[t]{0.48\linewidth}
\raggedright \textbf{(b)}\\[0.2em]
\includegraphics[width=\linewidth]{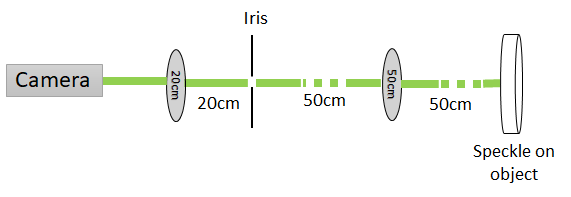}
\end{minipage}
\caption{Configuration for numerical simulations. (a) Formation of structured illumination on an object at the focus of a lens using a specified phase distribution on an SLM. (b) Subsequent imaging of the speckle-illuminated object with a $4f$ imager and variable NA.}
\label{fig:setup_schematic}
\end{figure}

To confirm the above theoretical conclusions in a concrete scenario, we first numerically model coherent and incoherent imaging with illumination using various forms of randomly spatially varying beams, including Rayleigh speckle, super-Rayleigh speckle, and sparse arrays of focal spots. Our modeled configuration is shown in Fig.~\ref{fig:setup_schematic}. A suitable phase pattern is imposed on a spatial light modulator (SLM) illuminated with a laser having a Gaussian intensity profile. The chosen illumination pattern is formed in the Fourier plane of the SLM at the focus of a $50\text{ cm}$ lens [Fig.~\ref{fig:setup_schematic}(a)]. The object is placed in the Fourier plane of the lens and imaged onto a CCD using a $4f$ imaging system. The NA of the imaging system is controlled with an aperture in the focal plane of the first lens of the $4f$ imager [Fig.~\ref{fig:setup_schematic}(b)].

The appropriate phase pattern to be imposed on the SLM is determined by a modified iterative Gerchberg--Saxton (GS) algorithm \cite{Gerchberg1972}. A simple uniformly distributed random phase pattern is used to create Rayleigh speckle. Other phase patterns are used to implement other forms of structured illumination.

\begin{figure}[htbp]
\centering
\begin{minipage}[t]{0.31\linewidth}
\raggedright \textbf{(a)}\\[0.2em]
\includegraphics[width=\linewidth]{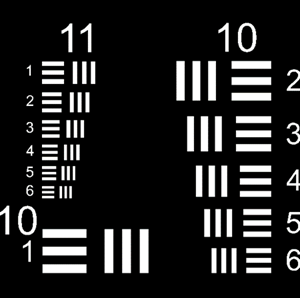}
\end{minipage}\hfill
\begin{minipage}[t]{0.31\linewidth}
\raggedright \textbf{(b)}\\[0.2em]
\includegraphics[width=\linewidth]{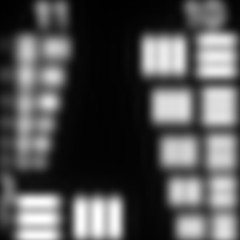}
\end{minipage}\hfill
\begin{minipage}[t]{0.31\linewidth}
\raggedright \textbf{(c)}\\[0.2em]
\includegraphics[width=\linewidth]{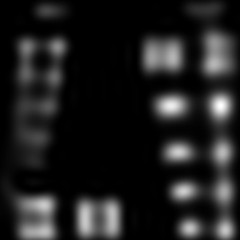}
\end{minipage}
\caption{(a) Groups 10 and 11 of the high-resolution USAF test plate; (b) numerically modeled direct incoherent image of the test plate with limited NA and uniform illumination; (c) numerically modeled direct coherent image of the test plate with limited NA and uniform illumination.}
\label{fig:usaf_numerical}
\end{figure}

For incoherent modeling, we used Eqs.~\ref{eq:incoherent_transport} and \ref{eq:sofi_moment_def}. For coherent modeling, we used Eqs.~\ref{eq:coherent_transport} and \ref{eq:sofi_moment_def}. For the test object, we use a USAF-1951 resolution test plate imaged in transmission, shown in Fig.~\ref{fig:usaf_numerical}(a). For this study, we concentrate on the set of bars in groups 10 and 11 of the high-resolution version of the test plate. Group 10 contains 6 elements shown starting with the large bars at the lower left in Fig.~\ref{fig:usaf_numerical}(a) and continuing down the right-hand column. The width and spacing of the bars in the elements of a group decrease successively by a factor of $2^{1/6}$, so that the width of the bars in the sixth element of group 10 (lower right) is smaller than that in the first element (lower left) by a factor of $2^{5/6}$. The widths of bars of corresponding elements in different groups differ by a factor of 2. The elements of Group 11 are in the left-hand column with spacing $2\times$ smaller than the corresponding element of Group 10, and will be resolved in some of the higher resolution modalities to be described in the following.

In the results that follow, the numerical aperture of the $4f$ imager was chosen so that the largest set of bars in group 10 is spaced by the Rayleigh limit. For our system, we define the Rayleigh limit for a set of bars when point sources located at the center of two adjacent bars produce the expected double-peaked pattern with $\eta=0.25$.

The Sparrow limit occurs when the image of two point sources shows no dip, corresponding to a separation that is $\sim 78\%$ of the Rayleigh separation. Referring to the resolution test plate in Fig.~\ref{fig:usaf_numerical}(a), if the largest bars in group 10 at the lower left are set at the Rayleigh separation, then the Sparrow separation occurs for a spacing between elements 3 and 4 of Group 10. Because the bars of the test plate have a 50\% duty cycle, they represent extended objects and therefore the measured dip between bars at the Rayleigh separation is less than the theoretical 0.75 value for two point sources; at the Sparrow limit, the image again exhibits no dip.

\begin{figure}[htbp]
\centering
\begin{minipage}[t]{0.4\linewidth}
\raggedright \textbf{(a)}\\[0.2em]
\includegraphics[width=0.8\linewidth]{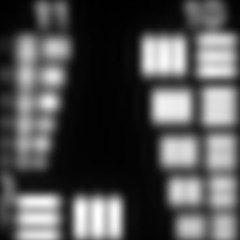}
\end{minipage}\hfill
\begin{minipage}[t]{0.4\linewidth}
\raggedright \textbf{(b)}\\[0.2em]
\includegraphics[width=0.8\linewidth]{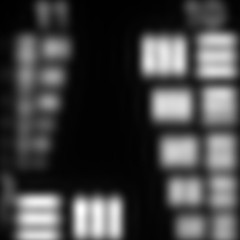}
\end{minipage}
\caption{Numerically modeled images of the resolution chart for (a) incoherent and (b) coherent Rayleigh speckle averaged over 2000 patterns. As with Fig.~\ref{fig:usaf_numerical}, the bars at the lower left are at the Rayleigh spacing.}
\label{fig:speckle_mean}
\end{figure}

In exploring the resolution limits of the various modalities with numerical modeling, we work in the regime where the speckle correlation length (or focal spot size) is smaller than the Rayleigh resolution limit. In the calculations that follow, the autocorrelation length of the Rayleigh speckle was set at approximately $0.25$ of the Rayleigh limit. In the regime of small speckle, the size of the speckle determines the minimum size of an object feature that can be resolved. For our calculations, this means that, depending on the illumination and post-processing modality used, bars down to the sixth element of Group 11 can potentially be resolved. However, our simulated regime is not truly in the limit of pointlike speckle, and so differences from this simplified theoretical result may be expected.

\begin{figure}[htbp]
\centering
\begin{minipage}[t]{0.31\linewidth}
\raggedright \textbf{(a)}\\[0.3em]
\includegraphics[width=\linewidth]{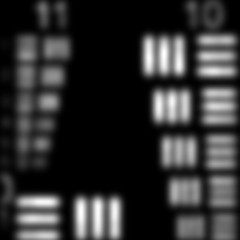}
\end{minipage}\hfill
\begin{minipage}[t]{0.31\linewidth}
\raggedright \textbf{(b)}\\[0.3em]
\includegraphics[width=\linewidth]{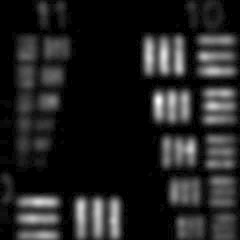}
\end{minipage}\hfill
\begin{minipage}[t]{0.31\linewidth}
\raggedright \textbf{(c)}\\[0.2em]
\includegraphics[width=\linewidth]{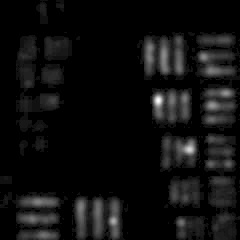}
\end{minipage}\\[0.8em]
\begin{minipage}[t]{0.31\linewidth}
\raggedright \textbf{(d)}\\[0.2em]
\includegraphics[width=\linewidth]{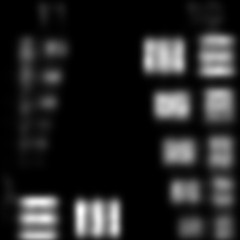}
\end{minipage}\hfill
\begin{minipage}[t]{0.31\linewidth}
\raggedright \textbf{(e)}\\[0.2em]
\includegraphics[width=\linewidth]{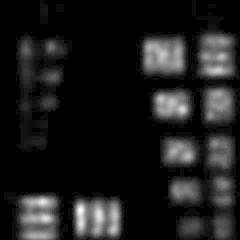}
\end{minipage}\hfill
\begin{minipage}[t]{0.31\linewidth}
\raggedright \textbf{(f)}\\[0.2em]
\includegraphics[width=\linewidth]{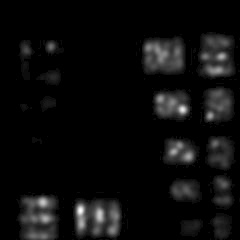}
\end{minipage}
\caption{(a--c) Numerically modeled incoherent image reconstruction using Rayleigh speckle and SOFI moments 2, 4, and 6. (d--f) Numerically modeled coherent image reconstruction using Rayleigh speckle and SOFI moments 2, 4, and 6. We have performed the following gamma adjustments for display purposes: (b) 0.60, (c) 0.49, (e) 0.53, (f) 0.53}
\label{fig:sofi_incoh_vs_coh}
\end{figure}

As a point of comparison, we first consider coherent and incoherent conventional imaging under uniform illumination. Simulated images of the resolution chart are shown in Figs.~\ref{fig:usaf_numerical}(b) and \ref{fig:usaf_numerical}(c), with the NA chosen so that the bars in the lower left are at the Rayleigh separation. In the incoherent image [Fig.~\ref{fig:usaf_numerical}(b)], the largest bars display a contrast dip between the bars, while elements near the Sparrow limit (elements 3 and 4) show no dip. The corresponding pattern for coherent imaging in Fig.~\ref{fig:usaf_numerical}(c) shows two bars located in the spaces between the three bars in the lower left of Fig.~\ref{fig:usaf_numerical}(b) and no structure for bars spaced at the Sparrow limit or smaller. As expected, the PSF or incoherent imaging appears narrower than that for coherent imaging \cite{GoodmanFourier}.

We then compare first-order coherent or incoherent images with Rayleigh-distributed speckle. The simulated images (Figure~\ref{fig:speckle_mean}) are produced by intensity averages over an ensemble of 2000 frames. In agreement with Eqs.~\ref{eq:incoh_avg} and \ref{eq:coh_first_order}, the average first-order coherent and incoherent images are identical, showing marginal resolution for bars spaced at the Rayleigh limit and no distinction for bars spaced at the Sparrow limit or below.

As predicted theoretically, differences appear in the higher-order moments of the SOFI analysis. Fig.~\ref{fig:sofi_incoh_vs_coh}(a--c) display  numerically modeled incoherent images reconstructed with Rayleigh speckle for SOFI moments 2, 4, 6 respectively. Consistent with past work in SOFI imaging, we observe that, for a finite number of frames, the intensity variation of the reconstructed images is an increasing function of moment number \cite{Dertinger2009}. As a result, in this paper we adjust image gamma to convey relevant features for display purposes.

For our numerically simulated incoherent image transport with Rayleigh speckle, the progression of moments shows not only improved contrast but improved resolution down to and below the Sparrow limit (see elements 4, 5 and 6 in Figs.~\ref{fig:sofi_incoh_vs_coh}a and \ref{fig:sofi_incoh_vs_coh}b, for example). While there is resolution improvement in Fig.~\ref{fig:sofi_incoh_vs_coh}c as well, it is not as noticeable in this display. The observed resolution behavior is consistent with Eq.~\ref{eq:incoh_nth_order} that predicts improved resolution for higher order SOFI moments with incoherent image transport. 

This behavior can be contrasted with that shown in Figs.~\ref{fig:sofi_incoh_vs_coh}(d--f) for coherent SOFI imaging with Rayleigh speckle. While the contrast improves for the first two or three elements of Group 10, there is no improvement in the resolution at the Sparrow limit or below. True resolution improvement would produce visible bar structure at the Sparrow limit (element 3 of group 10) or below.

This behavior is in agreement with the expectation that reconstruction using the higher SOFI moments and coherent Rayleigh speckle is equivalent to raising the direct incoherent image to the power of the SOFI moment as predicted by equation Eq.~\ref{eq:coh_nth_order}. This comparison illustrates that, for coherent image transport, the higher order SOFI moments can improve contrast that already exists in the pattern, but resolution is not improved.

\section{Experimental Results with Rayleigh Speckle}
\begin{figure}[htbp]
\centering
\includegraphics[width=0.85\linewidth]{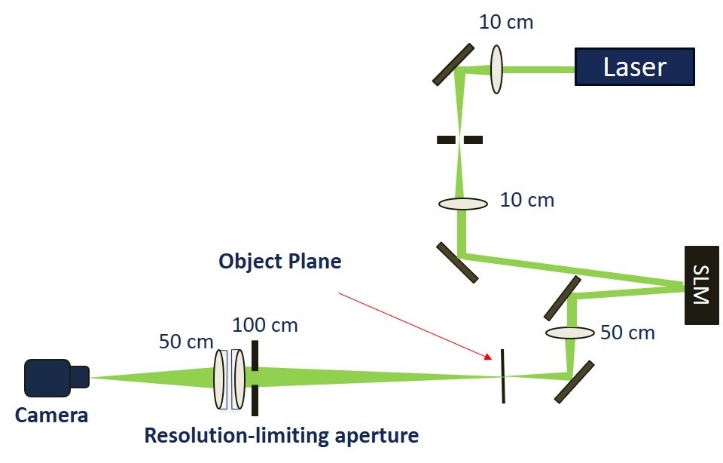}
\caption{Schematic diagram of the experimental setup for sub-Rayleigh imaging with structured illumination.}
\label{fig:exp_setup}
\end{figure}

Experimental investigation of imaging with Rayleigh speckle was performed with the apparatus shown in Fig.~\ref{fig:exp_setup}. A laser beam is expanded through a telescope to fill an SLM. A phase pattern is imposed on the SLM to produce the desired structure at the target in the focal plane of a $50\text{ cm}$ lens. The target is imaged in transmission at $2\times$ demagnification with a pair of achromatic doublets. The NA of the imaging system is controlled by an adjustable iris placed before the imaging lenses.

\begin{figure}[htbp]
\centering
\includegraphics[width=0.65\linewidth]{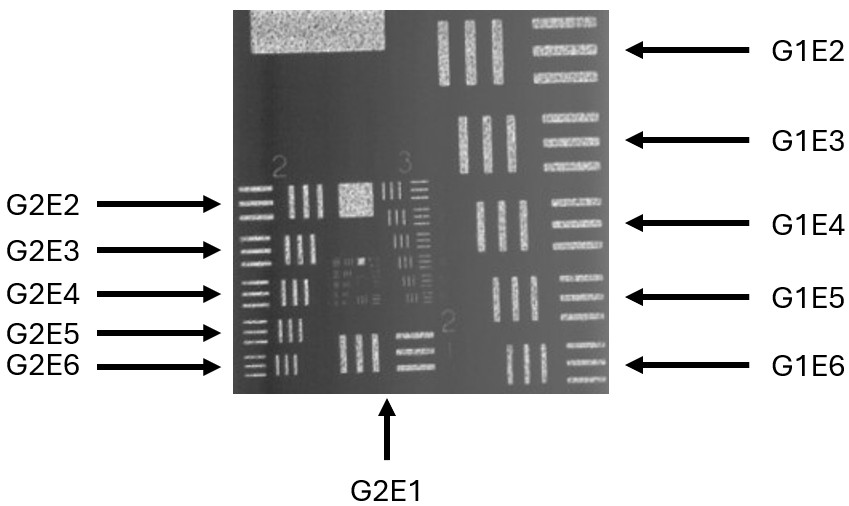}
\caption{Section of the USAF resolution chart used for experiments. Images are obtained of elements in group 1 (right) and group 2 (lower left). G$n$E$m$ denotes Group $n$, Element $m$.}
\label{fig:usaf_chart_exp}
\end{figure}

The section of the USAF resolution chart used for our experiments is shown in Fig.~\ref{fig:usaf_chart_exp}. Images were obtained using groups 1 and 2. The bars in the largest element of group 1 have a center-to-center spacing of $500~\mu\text{m}$ but are not shown because of the limited field of view of the experimental apparatus. In our chart, the width of the bright bars is about one-half of the width of the black space between them, giving a width of the bright bars in the first element of group 1 of about $170\text{ }\mu\text{m}$. As with the chart used for the numerical modeling, the width of the bars and the center-to-center spacing step down by a factor $2^{1/6}$ for the smaller elements in a group.

\begin{figure}[htbp]
\centering
\begin{minipage}[t]{0.4\linewidth}
\raggedright \textbf{(a)}\\[0.2em]
\includegraphics[width=\linewidth]{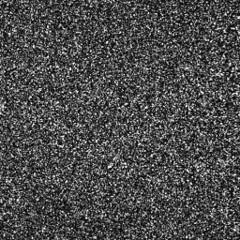}
\end{minipage}\hfill
\begin{minipage}[t]{0.4\linewidth}
\raggedright \textbf{(b)}\\[0.2em]
\includegraphics[width=\linewidth]{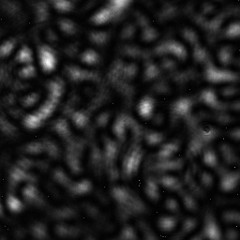}
\end{minipage}\\[0.8em]
\begin{minipage}[t]{0.48\linewidth}
\raggedright \textbf{(c)}\\[0.2em]
\includegraphics[width=\linewidth]{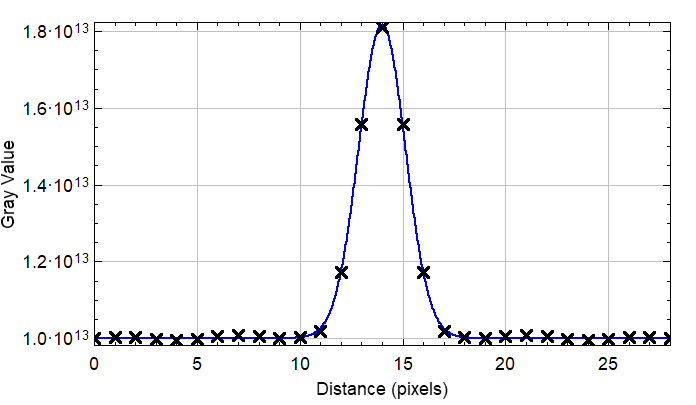}
\end{minipage}\hfill
\begin{minipage}[t]{0.48\linewidth}
\raggedright \textbf{(d)}\\[0.2em]
\includegraphics[width=\linewidth]{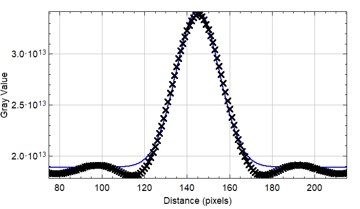}
\end{minipage}
\caption{Experimental images of coherent Rayleigh speckle illumination, with camera pixel size 6.45~$\mu\text{m}$. (a) Coherent Rayleigh speckle in the object plane. (b) Coherent Rayleigh speckle in the image plane. (c) Line cut through the autocorrelation of Rayleigh speckle in the object plane ($1/e$ diameter $= 30\text{ }\mu\text{m}$). (d) Line cut through the autocorrelation of Rayleigh speckle in the image plane referenced to the object plane ($1/e$ diameter $= 265\text{ }\mu\text{m}$).}
\label{fig:speckle_autocorr}
\end{figure}

A camera image of the Rayleigh speckle developed in the object plane is shown in Fig.~\ref{fig:speckle_autocorr}(a), with a line cut through its autocorrelation function shown in Fig.~\ref{fig:speckle_autocorr}(c). A line cut through the autocorrelation function of the speckle in the image plane is shown in Fig.~\ref{fig:speckle_autocorr}(d). The autocorrelation diameter of the speckle in the image plane ($265\text{ }\mu\text{m}$) is $8.8\times$ larger than that in the object plane ($30\text{ }\mu\text{m}$).

\begin{figure}[htbp]
\centering
\begin{minipage}[t]{0.235\linewidth}
\raggedright \textbf{(a)}\\[0.2em]
\includegraphics[width=\linewidth]{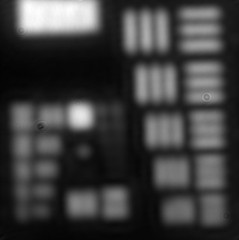}
\end{minipage}\hfill
\begin{minipage}[t]{0.235\linewidth}
\raggedright \textbf{(b)}\\[0.2em]
\includegraphics[width=\linewidth]{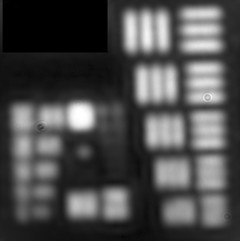}
\end{minipage}\hfill
\begin{minipage}[t]{0.235\linewidth}
\raggedright \textbf{(c)}\\[0.2em]
\includegraphics[width=\linewidth]{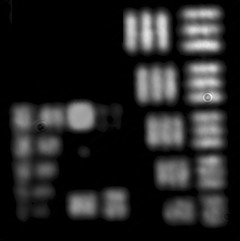}
\end{minipage}\hfill
\begin{minipage}[t]{0.235\linewidth}
\raggedright \textbf{(d)}\\[0.2em]
\includegraphics[width=\linewidth]{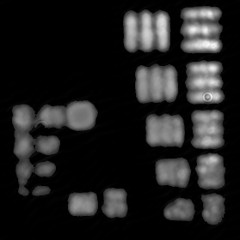}
\end{minipage}
\caption{Experimental images of resolution chart groups 1 and 2 using coherent Rayleigh speckle illumination and various SOFI moments. A gamma correction is applied for visibility as described in the text. (a) first-order mean image ($\gamma=0.6$); (b) second SOFI moment ($\gamma=0.3$); (c) fourth SOFI moment ($\gamma=0.25$); (d) sixth SOFI moment ($\gamma=0.2$).}
\label{fig:exp_rayleigh_images}
\end{figure}

\begin{figure}[htbp]
\centering
\begin{minipage}[t]{0.235\linewidth}
\includegraphics[width=\linewidth]{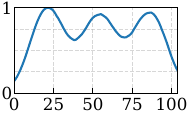}\\[0.2em]
\centering \small \textbf{(a)} Group 1 element 3,\\ $\eta = 0.32$
\end{minipage}\hfill
\begin{minipage}[t]{0.235\linewidth}
\includegraphics[width=\linewidth]{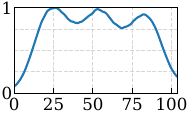}\\[0.2em]
\centering \small \textbf{(b)} Group 1 element 4,\\ $\eta = 0.22$
\end{minipage}\hfill
\begin{minipage}[t]{0.235\linewidth}
\includegraphics[width=\linewidth]{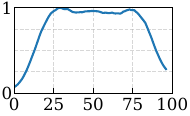}\\[0.2em]
\centering \small \textbf{(c)} Group 1 element 5,\\ $\eta = 0.03$
\end{minipage}\hfill
\begin{minipage}[t]{0.235\linewidth}
\includegraphics[width=\linewidth]{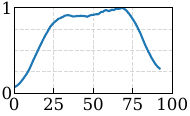}\\[0.2em]
\centering \small \textbf{(d)} Group 1 element 6,\\ $\eta = 0$
\end{minipage}\\[1em]
\begin{minipage}[t]{0.235\linewidth}
\includegraphics[width=\linewidth]{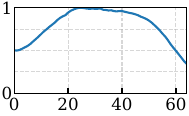}\\[0.2em]
\centering \small \textbf{(e)} Group 2 element 3,\\ $\eta = 0$
\end{minipage}\hfill
\begin{minipage}[t]{0.235\linewidth}
\includegraphics[width=\linewidth]{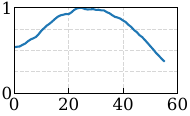}\\[0.2em]
\centering \small \textbf{(f)} Group 2 element 4,\\ $\eta = 0$
\end{minipage}\hfill
\begin{minipage}[t]{0.235\linewidth}
\includegraphics[width=\linewidth]{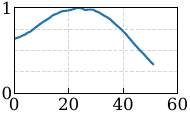}\\[0.2em]
\centering \small \textbf{(g)} Group 2 element 5,\\ $\eta = 0$
\end{minipage}\hfill
\begin{minipage}[t]{0.235\linewidth}
\end{minipage}
\caption{Line cuts of various elements of the mean image taken with coherent Rayleigh speckle illumination [Fig.~\ref{fig:exp_rayleigh_images}(a)]. No gamma adjustment is applied. The captions show the inferred image contrast value $\eta$ for Group 1 and Group 2 chart elements.}
\label{fig:linecuts_mean_rayleigh}
\end{figure}

\begin{figure}[htbp]
\centering
\begin{minipage}[t]{0.235\linewidth}
\includegraphics[width=\linewidth]{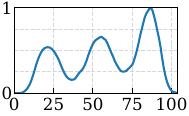}\\[0.2em]
\centering \small \textbf{(a)} Group 1 element 3,\\ $\eta = 0.74$
\end{minipage}\hfill
\begin{minipage}[t]{0.235\linewidth}
\includegraphics[width=\linewidth]{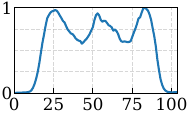}\\[0.2em]
\centering \small \textbf{(b)} Group 1 element 4,\\ $\eta = 0.37$
\end{minipage}\hfill
\begin{minipage}[t]{0.235\linewidth}
\includegraphics[width=\linewidth]{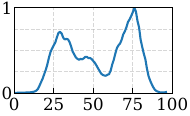}\\[0.2em]
\centering \small \textbf{(c)} Group 1 element 5,\\ $\eta = 0.25$
\end{minipage}\hfill
\begin{minipage}[t]{0.235\linewidth}
\includegraphics[width=\linewidth]{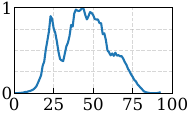}\\[0.2em]
\centering \small \textbf{(d)} Group 1 element 6,\\ $\eta = 0$
\end{minipage}\\[1em]
\begin{minipage}[t]{0.235\linewidth}
\includegraphics[width=\linewidth]{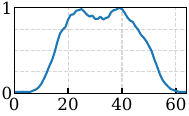}\\[0.2em]
\centering \small \textbf{(e)} Group 2 element 3,\\ $\eta = 0$
\end{minipage}\hfill
\begin{minipage}[t]{0.235\linewidth}
\includegraphics[width=\linewidth]{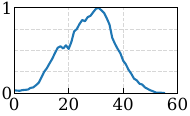}\\[0.2em]
\centering \small \textbf{(f)} Group 2 element 4,\\ $\eta = 0$
\end{minipage}\hfill
\begin{minipage}[t]{0.235\linewidth}
\includegraphics[width=\linewidth]{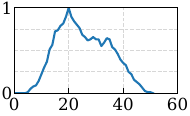}\\[0.2em]
\centering \small \textbf{(g)} Group 2 element 5,\\ $\eta = 0$
\end{minipage}\hfill
\begin{minipage}[t]{0.235\linewidth}
\end{minipage}
\caption{Line cuts of various elements obtained with coherent Rayleigh speckle and the sixth SOFI moment [Fig.~\ref{fig:exp_rayleigh_images}(d)] without gamma adjustment, showing measured image contrast value $\eta$ for Group 1 and Group 2 elements.}
\label{fig:linecuts_m6_rayleigh}
\end{figure}

Figure~\ref{fig:exp_rayleigh_images} shows experimental images of groups 1 and 2 of the resolution chart taken with Rayleigh speckle. The gamma of each of the images in Fig.~\ref{fig:exp_rayleigh_images} was adjusted as noted in the Figure for display purposes. To provide quantitative estimates of image contrast, we additionally plot line cuts through particular sets of bars in the resolution chart with no gamma adjustment. Where possible, we estimate the image contrast $\eta$ using the line cut. Because each set of bars in the chart contains three bars and two dark regions between the bars, we average the three peak values in the line cut, and also average the two dips in the line cut, to estimate $\eta$.  If distinct peak and dip values are not discernible at the expected locations, we conclude that $\eta=0$ within the margin of experimental error. Line cuts for elements 3--6 of group 1 and elements 3--5 of group 2 are shown for the mean image of Fig.~\ref{fig:exp_rayleigh_images} in Fig.~\ref{fig:linecuts_mean_rayleigh} and for the sixth SOFI moment of Fig.~\ref{fig:exp_rayleigh_images} in Fig.~\ref{fig:linecuts_m6_rayleigh}.

At the Rayleigh limit for two point sources located at the center of two adjacent bright bars, $\eta=0.25$ in conventional direct imaging. From Fig.~\ref{fig:linecuts_mean_rayleigh}, the bars in element 4 are spaced close to the Rayleigh limit for the NA used in this experiment. Spacing of bars at the Sparrow limit should occur for the element number two greater than the Rayleigh limit, here element 6. As seen in Fig.~\ref{fig:linecuts_mean_rayleigh}(d), the line cut for element 6 shows no dip ($\eta=0$), consistent with the Sparrow limit. Line cuts for elements 3, 4, and 5 of group 2 show peaked structure, consistent with the bars of those elements being closer together than the Sparrow limit.

Comparison of the line cuts for the various elements from the mean image (Fig.~\ref{fig:linecuts_mean_rayleigh}) and the corresponding elements from the image reconstructed with the sixth SOFI moment (Fig.~\ref{fig:linecuts_m6_rayleigh}) shows that the contrast has increased for elements 3, 4 and 5 of group 1, but not for element 6 of group 1 or any of the elements in group 2. This provides experimental confirmation of our theoretical prediction that use of higher order SOFI moments with images obtained with coherent Rayleigh speckle can increase contrast but not resolution.

\section{Non-Rayleigh Speckle}
We have pointed out that the failure of small delta-correlated Rayleigh speckle to provide enhanced resolution when used with higher order SOFI moments is a fundamental property of illumination with coherent speckle with Rayleigh statistics and  arises from the combination of the randomly phased field amplitudes of the speckles under the Rayleigh resolution blur. We now consider use of speckle with non-Rayleigh statistics for providing enhanced spatial resolution. There are a multitude of statistical distributions other than Rayleigh that one could consider. Multiple authors have discussed the generation of non-Rayleigh speckle of various forms \cite{Li2016,Bender2018,Bromberg2014}. In this section, we examine a specific form of non-Rayleigh speckle, namely a distribution formed by raising the intensity of the Rayleigh speckle to an integer power, termed a super Rayleigh distribution. The Rayleigh statistics of the speckle formed with ground glass, along with coherent image transport, led directly to Eq.~\ref{eq:coh_nth_order} for the intensity of the coherent image with the SOFI moments, allowing improvement only in contrast but not resolution. Super-Rayleigh speckle can be produced with the system shown in Figs.~\ref{fig:setup_schematic}(a) and \ref{fig:setup_schematic}(b) with suitable phase distributions on the SLM using the modified GS algorithm.

\begin{figure}[htbp]
\centering
\begin{minipage}[t]{0.48\linewidth}
\raggedright \textbf{(a)}\\[0.2em]
\includegraphics[width=\linewidth]{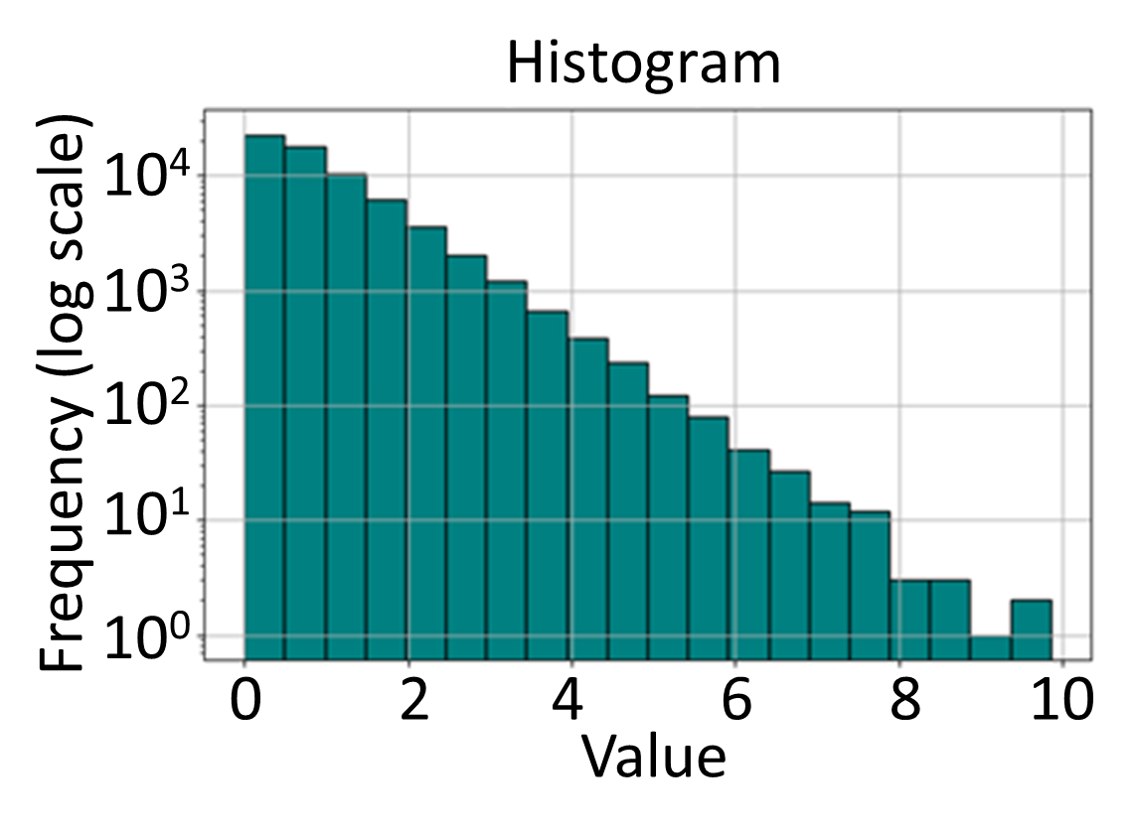}
\end{minipage}\hfill
\begin{minipage}[t]{0.48\linewidth}
\raggedright \textbf{(b)}\\[0.2em]
\includegraphics[width=0.7\linewidth]{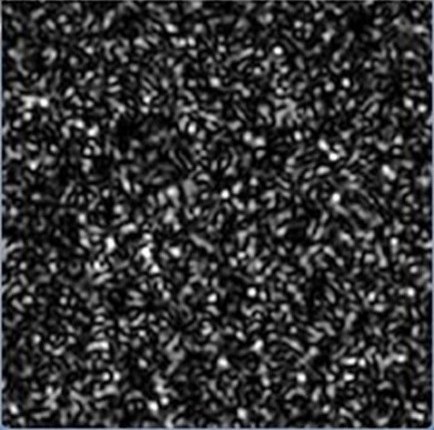}
\end{minipage}\\[0.8em]
\begin{minipage}[t]{0.48\linewidth}
\raggedright \textbf{(c)}\\[0.2em]
\includegraphics[width=\linewidth]{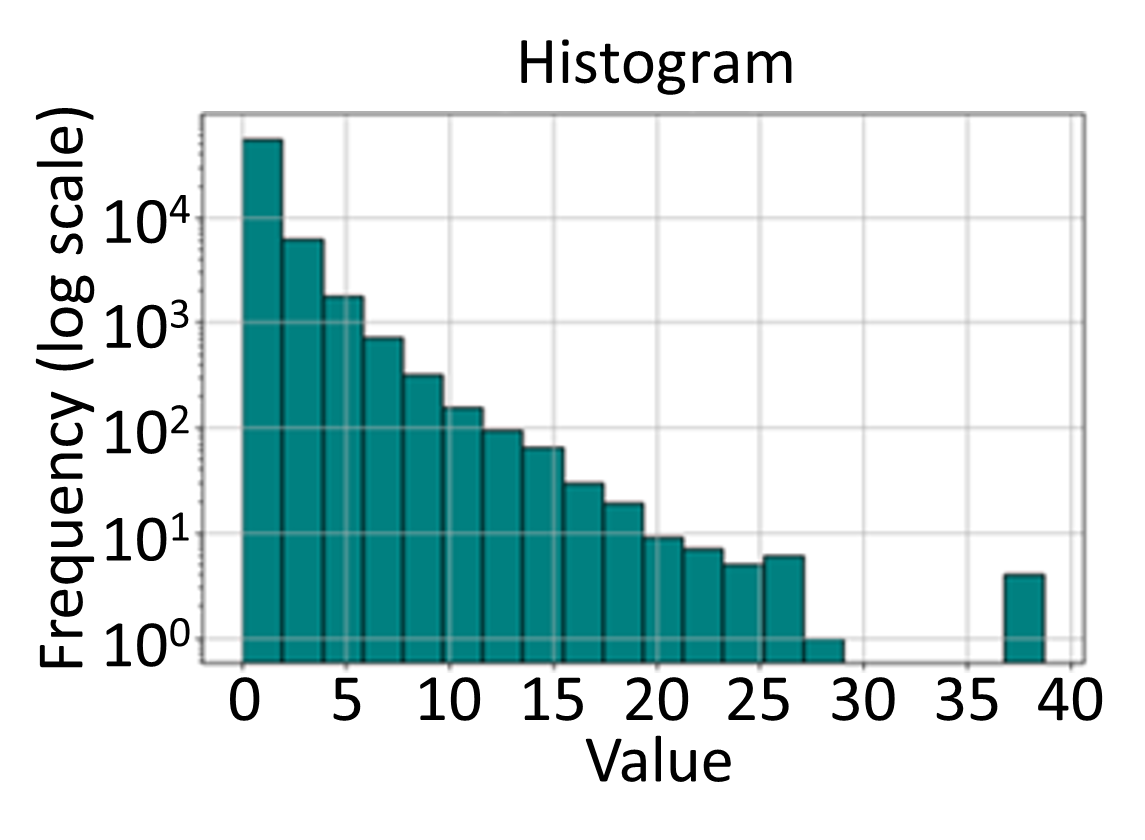}
\end{minipage}\hfill
\begin{minipage}[t]{0.48\linewidth}
\raggedright \textbf{(d)}\\[0.2em]
\includegraphics[width=0.7\linewidth]{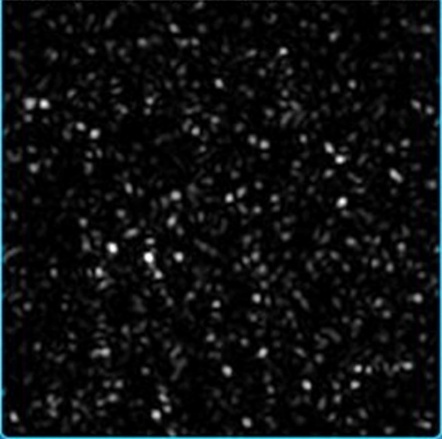}
\end{minipage}\\[0.8em]
\begin{minipage}[t]{0.48\linewidth}
\raggedright \textbf{(e)}\\[0.2em]
\includegraphics[width=\linewidth]{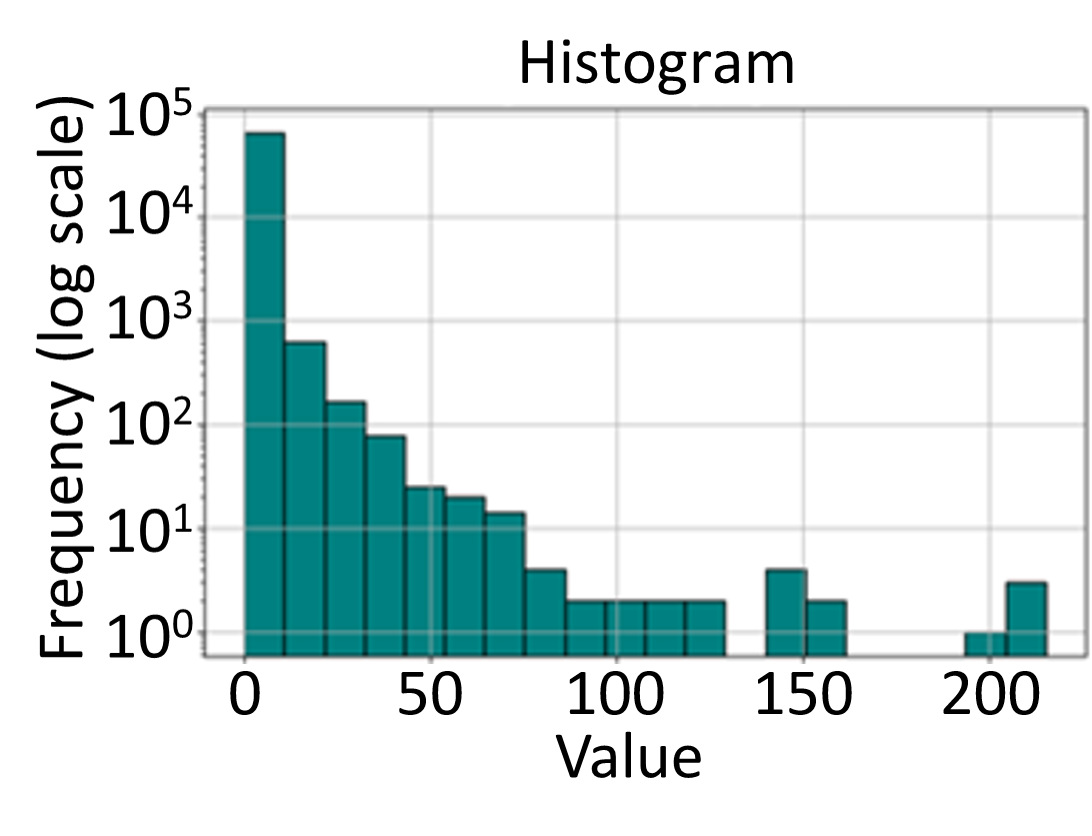}
\end{minipage}\hfill
\begin{minipage}[t]{0.48\linewidth}
\raggedright \textbf{(f)}\\[0.2em]
\includegraphics[width=0.7\linewidth]{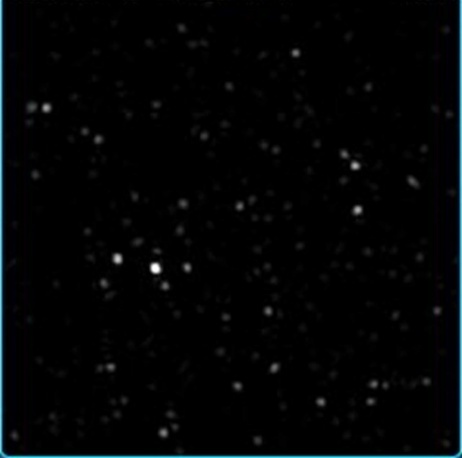}
\end{minipage}
\caption{Histograms and images of speckle distributions numerically generated using the SLM and GS algorithms: The phase distribution on the SLM was configured so that pixels in groups of 8 had the same phase, forming macro pixels. (a,b) Rayleigh speckle ($C=0.94$, $\text{FWHM}=29$); (c,d) super-Rayleigh $n=2$ ($C=1.7$, $\text{FWHM}=33$); (e,f) super-Rayleigh $n=4$ ($C=4.0$, $\text{FWHM}=34$).}
\label{fig:super_rayleigh_hists}
\end{figure}

We will show in this section that use of speckle with super-Rayleigh statistics can allow improvement of resolution as well as contrast in coherent images. Similar concepts and conclusions were discussed in \cite{Zhang2016}. Here we will show with numerical modeling that super Rayleigh speckle can provide resolution beyond the Sparrow limit. The PDF of the super Rayleigh speckle is given by
\begin{equation}
P_\text{SR}(I_\text{SR}) = \frac{(n!)^{1/n}}{n \langle I_\text{SR}\rangle}\exp{\left[-(n!)^{1/n} \left(\frac{I_\text{SR}}{\langle I_\text{SR}\rangle}\right)^{1/n}\right]}\left(\frac{I_\text{SR}}{\langle I_\text{SR}\rangle}\right)^\frac{1-n}{n}
\label{eq:super_rayleigh_pdf}
\end{equation}
where $I_\text{SR}$ is the intensity in the super-Rayleigh speckle field. Equation \ref{eq:super_rayleigh_pdf} was derived using a standard form for transforming probability density functions such as that given as equation 2.5-11 in Ref.~\cite{GoodmanStatOptics} along with Eq.~\ref{eq:rayleigh_dist} and the relation $I_\text{SR} = I_\text{Rayleigh}^n$. Examples of the histograms for various powers are shown in Fig.~\ref{fig:super_rayleigh_hists} along with images of the resultant speckle.

We note that the PDFs for the higher order speckles extend to higher intensities relative to the 1/e width and the lower intensities near zero are more strongly emphasized. The ideal contrasts for the speckle distributions with different powers are shown in Table~\ref{tab:speckle_stats}.

\begin{table}[htbp]
\centering
\caption{Contrast and Autocorrelation $1/e$ Width for Rayleigh and Non-Rayleigh Speckle}
\label{tab:speckle_stats}
\begin{tabular}{lcc}
\hline
Speckle Distribution & Contrast ($C$) & Autocorrelation $1/e$ Width (pixels) \\
\hline
Rayleigh speckle ($I$) & 1.00 & 34 \\
Non-Rayleigh ($I^2$) & 2.26 & 32 \\
Non-Rayleigh ($I^3$) & 4.25 & 28 \\
\hline
\end{tabular}
\end{table}

The autocorrelation widths are approximately equal while the contrast increases significantly for the higher powers. Comparison of Fig.~\ref{fig:super_rayleigh_hists} with Table~\ref{tab:speckle_stats} shows the super Rayleigh speckle generated with the SLM and the GS algorithm is close to the ideal but not exact.

\begin{figure}[htbp]
\centering
\begin{minipage}[b]{0.235\linewidth}
\centering \textbf{mean}\\[0.3em]
\end{minipage}\hfill
\begin{minipage}[b]{0.235\linewidth}
\centering \textbf{$m=2$}\\[0.3em]
\end{minipage}\hfill
\begin{minipage}[b]{0.235\linewidth}
\centering \textbf{$m=4$}\\[0.3em]
\end{minipage}\hfill
\begin{minipage}[b]{0.235\linewidth}
\centering \textbf{$m=6$}\\[0.3em]
\end{minipage}\\[0.2em]
\begin{minipage}[t]{0.235\linewidth}
\raggedright \textbf{(a)}\\[0.2em]
\includegraphics[width=\linewidth]{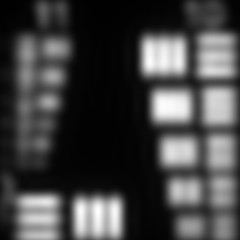}
\end{minipage}\hfill
\begin{minipage}[t]{0.235\linewidth}
\raggedright \textbf{(b)}\\[0.2em]
\includegraphics[width=\linewidth]{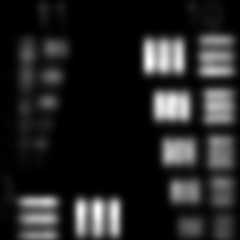}
\end{minipage}\hfill
\begin{minipage}[t]{0.235\linewidth}
\raggedright \textbf{(c)}\\[0.2em]
\includegraphics[width=\linewidth]{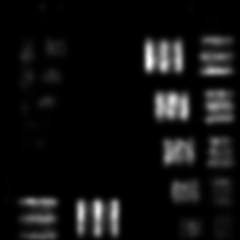}
\end{minipage}\hfill
\begin{minipage}[t]{0.235\linewidth}
\raggedright \textbf{(d)}\\[0.2em]
\includegraphics[width=\linewidth]{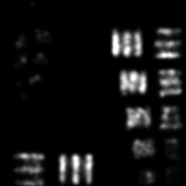}
\end{minipage}\\[0.8em]
\begin{minipage}[t]{0.235\linewidth}
\raggedright \textbf{(e)}\\[0.2em]
\includegraphics[width=\linewidth]{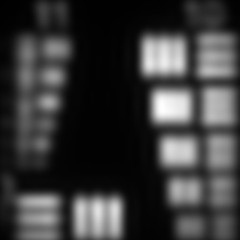}
\end{minipage}\hfill
\begin{minipage}[t]{0.235\linewidth}
\raggedright \textbf{(f)}\\[0.2em]
\includegraphics[width=\linewidth]{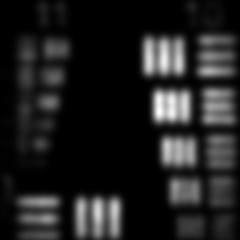}
\end{minipage}\hfill
\begin{minipage}[t]{0.235\linewidth}
\raggedright \textbf{(g)}\\[0.2em]
\includegraphics[width=\linewidth]{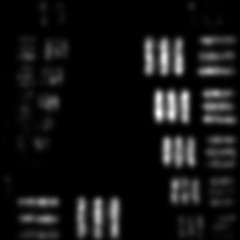}
\end{minipage}\hfill
\begin{minipage}[t]{0.235\linewidth}
\raggedright \textbf{(h)}\\[0.2em]
\includegraphics[width=\linewidth]{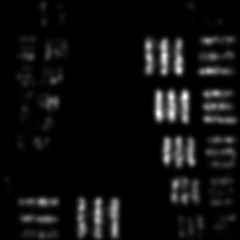}
\end{minipage}\\[0.8em]
\begin{minipage}[t]{0.235\linewidth}
\raggedright \textbf{(i)}\\[0.2em]
\includegraphics[width=\linewidth]{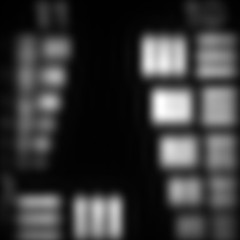}
\end{minipage}\hfill
\begin{minipage}[t]{0.235\linewidth}
\raggedright \textbf{(j)}\\[0.2em]
\includegraphics[width=\linewidth]{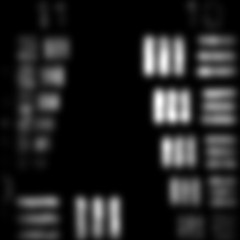}
\end{minipage}\hfill
\begin{minipage}[t]{0.235\linewidth}
\raggedright \textbf{(k)}\\[0.2em]
\includegraphics[width=\linewidth]{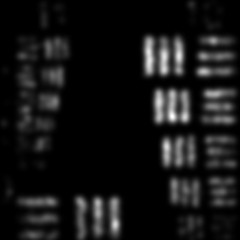}
\end{minipage}\hfill
\begin{minipage}[t]{0.235\linewidth}
\raggedright \textbf{(l)}\\[0.2em]
\includegraphics[width=\linewidth]{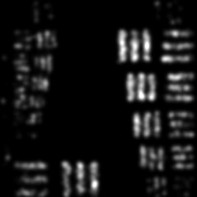}
\end{minipage}
\caption{Numerically modeled reconstructed images with coherent super-Rayleigh speckle averaged over 10,000 frames: (a--d) $I^2$ speckle for mean, $m=2, 4, 6$; (e--h) $I^4$ speckle for mean, $m=2, 4, 6$; (i--l) $I^6$ speckle for mean, $m=2, 4, 6$. Columns correspond to the mean image, and SOFI moments $m=2$, $m=4$, and $m=6$, respectively. Gamma values adjusted for display.}
\label{fig:super_rayleigh_recons}
\end{figure}

We have numerically simulated imaging of the same resolution chart shown in Fig.~\ref{fig:usaf_numerical}(a) with super Rayleigh distributions with powers 2, 4, 6. Results for averaging and using the various SOFI moments are shown in Fig.~\ref{fig:super_rayleigh_recons}. The gamma of these images has been adjusted for display purposes.

We observe that the mean images in Fig.~\ref{fig:super_rayleigh_recons} (first column), are comparable to the mean images shown in Fig.~\ref{fig:usaf_numerical}(b), as discussed earlier for Rayleigh speckle. However, the images in Figs.~\ref{fig:super_rayleigh_recons} show increasingly improved resolution to the Sparrow limit and below. The images in Figs.~\ref{fig:super_rayleigh_recons}(k) and \ref{fig:super_rayleigh_recons}(l) show bar structure into the first elements of the smaller group 11. This demonstrates that coherent imaging with super-Rayleigh speckle and higher order SOFI moments can provide improved resolution as well as higher image contrast.

\section{Single-Spot Illumination and Sparse Arrays}

\begin{figure}[htbp]
\centering
\includegraphics[width=0.45\linewidth]{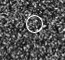}
\caption{Enlarged section of Rayleigh speckle in the object plane with a circle indicating the resolution blur diameter at the object plane.}
\label{fig:speckle_blur_enlarged}
\end{figure}

The results presented for SOFI imaging with coherent and incoherent image transport thus far appear to be in contradiction with behavior predicted in several published papers \cite{Li2019,Wang2015,Oh2013}. Here we reconcile those apparent differences. The papers typified by Ref.~\cite{Oh2013} present a theory for imaging with Rayleigh speckle using the coherent image transport forms of Eq.~\ref{eq:coherent_transport}. After deriving a general expression, they examine behavior in the limit of delta-correlated Rayleigh speckle and conclude that the result predicts the same improved resolution behavior predicted here for incoherent delta-correlated Rayleigh speckle. In their transition to the delta-correlated regime, they present the claim that it is analogous to prior results that implemented single-spot scanning \cite{Mouradian2011,Giovannetti2009,Guerrieri2010}. The difficulty with this line of reasoning is that because of the unit contrast of Rayleigh speckle, the spacing of coherent Rayleigh speckles is comparable to the coherence length. As a result, in the delta-correlated limit we would expect multiple coherent speckles, not just one, under a single resolution blur. Fig.~\ref{fig:speckle_blur_enlarged} shows an enlarged section of the Rayleigh speckle in the object plane shown in Fig.~\ref{fig:speckle_autocorr}(a). Also shown as a white circle is the $1/e$ diameter of the autocorrelation function of the speckle in the image plane referenced to the object plane. This figure gives a graphic illustration of the presence of multiple speckles under the resolution blur for our experimental parameters. This results in the coherent interference of the speckles under the resolution blur, leading to the results presented earlier for coherent speckle with no improvement in resolution for higher order SOFI moments (Fig.~\ref{fig:sofi_incoh_vs_coh}).

The failure of coherent Rayleigh speckle to improve resolution stems from mutual interference among multiple randomly phased speckles within the resolution blur [Fig.~\ref{fig:speckle_blur_enlarged}]. When isolated spots are spaced farther apart than the width of the resolution blur, only a single spot falls within the blur at any instant, eliminating inter-spot interference. This condition is analogous to single-spot quantum imaging \cite{Giovannetti2009,Guerrieri2010} and parallel-spot illumination \cite{Klingmann2024}. This approach should provide improved resolution, not just improved contrast, and has the potential for producing higher quality images than are obtained with the super-Rayleigh speckle approach. Similar to super-Rayleigh speckles, the phase arrays required to be applied to the SLM for producing different focal spot patterns can be stored so that the SLM can be updated at rates of ms or faster, allowing acquisition of high-quality superresolution images in times of the order of seconds.

\begin{figure}[htbp]
\centering
\begin{minipage}[t]{0.48\linewidth}
\raggedright \textbf{(a)}\\[0.2em]
\includegraphics[width=0.6\linewidth]{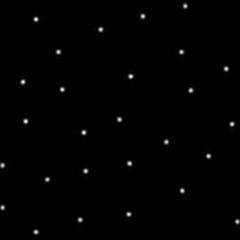}
\end{minipage}\hfill
\begin{minipage}[t]{0.48\linewidth}
\raggedright \textbf{(b)}\\[0.2em]
\includegraphics[width=0.6\linewidth]{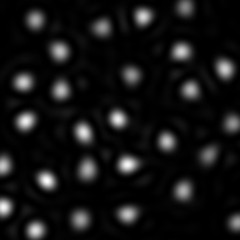}
\end{minipage}
\caption{(a) Numerically modeled pattern of random sparse focal spots at the object plane. (b) Image of the pattern without a mask in the object plane.}
\label{fig:focal_spot_array}
\end{figure}

\begin{figure}[htbp]
\centering
\begin{minipage}[t]{0.31\linewidth}
\raggedright \textbf{(a)}\\[0.2em]
\includegraphics[width=\linewidth]{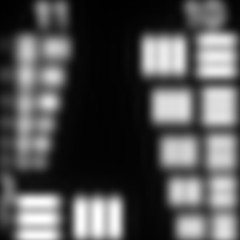}
\end{minipage}\hfill
\begin{minipage}[t]{0.31\linewidth}
\raggedright \textbf{(b)}\\[0.2em]
\includegraphics[width=\linewidth]{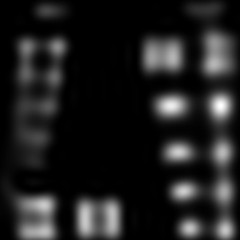}
\end{minipage}\hfill
\begin{minipage}[t]{0.31\linewidth}
\raggedright \textbf{(c)}\\[0.2em]
\includegraphics[width=\linewidth]{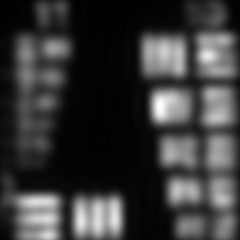}
\end{minipage}\\[0.8em]
\begin{minipage}[t]{0.31\linewidth}
\raggedright \textbf{(d)}\\[0.2em]
\includegraphics[width=\linewidth]{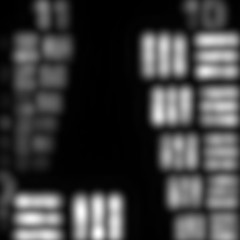}
\end{minipage}\hfill
\begin{minipage}[t]{0.31\linewidth}
\raggedright \textbf{(e)}\\[0.2em]
\includegraphics[width=\linewidth]{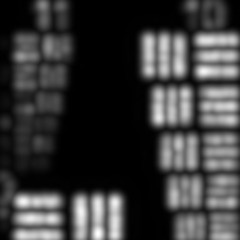}
\end{minipage}\hfill
\begin{minipage}[t]{0.31\linewidth}
\raggedright \textbf{(f)}\\[0.2em]
\includegraphics[width=\linewidth]{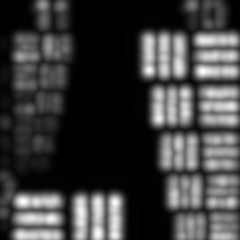}
\end{minipage}
\caption{(a,b) Numerically simulated incoherent and coherent images of the resolution chart illuminated by sparse focal spot arrays. (c) Mean image averaged over 1000 frames. Images reconstructed from SOFI moments from the same ensemble of frames: (d) $m=2$, (e) $m=4$, and (f) $m=6$ for the same ensemble of frames. The gamma of the SOFI-reconstructed images has been adjusted for display purposes to compensate for image dynamic range: (d) 0.5, (e) 0.3, (f) 0.2. }
\label{fig:focal_spot_sim_recons}
\end{figure}

Figure~\ref{fig:focal_spot_array} shows an example of a sparse focal spot array pattern, and Fig.~\ref{fig:focal_spot_sim_recons} presents numerically reconstructed images using sparse spot arrays for SOFI moments $m=2, 4, 6$. The spots in Fig.~\ref{fig:focal_spot_array}(b) are larger than those in Fig.~\ref{fig:focal_spot_array}(a) because of the resolution blur, but the spots are clearly spaced farther apart than the width of the resolution blur, leading to improved resolution. 
For the distribution in Fig.~\ref{fig:focal_spot_array}(a) it is expected that attainable resolution should be below Sparrow and into Group 11 on the resolution chart. Enhanced resolution extends well beyond the Sparrow limit with significantly fewer frames ($1000$ frames) compared to super-Rayleigh speckle.

These results may also explain the images with improved resolution using Rayleigh speckle presented in Refs.~\cite{Li2019,Oh2013}. In those papers the experimental conditions of the images with improved resolution corresponded to a combination of Rayleigh resolution limit, feature size of the object, and correlation length of the Rayleigh speckle that produced a condition in which there was dominantly one transmitted speckle under the NA blur. Such conditions can lead to improved resolution with Rayleigh speckle in a similar manner to the sparse array of spots discussed here, but are not generalizable to a wider set of conditions.

\section{Experimental Results for Sparse Focal Spot Arrays}
\begin{figure}[htbp]
\centering
\begin{minipage}[t]{0.48\linewidth}
\raggedright \textbf{(a)}\\[0.2em]
\includegraphics[width=\linewidth]{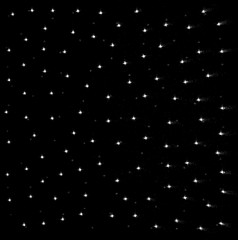}
\end{minipage}\hfill
\begin{minipage}[t]{0.48\linewidth}
\raggedright \textbf{(b)}\\[0.2em]
\includegraphics[width=\linewidth]{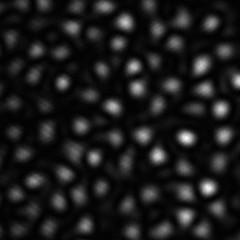}
\end{minipage}
\caption{Experimental sparse focal spot distributions: (a) object plane ($1/e$ diameter $= 50\text{ }\mu\text{m}$); (b) image plane without resolution chart ($1/e$ diameter $= 322\text{ }\mu\text{m}$).}
\label{fig:exp_spots}
\end{figure}

The SLM of Fig.~\ref{fig:exp_setup} was programmed using the modified GS algorithm to generate random sparse arrays of small focal spots in the object plane [Fig.~\ref{fig:exp_spots}(a)], producing spots with a $1/e$ diameter of $50\text{ }\mu\text{m}$ in the object plane and $322\text{ }\mu\text{m}$ in the image plane with no target mask [Fig.~\ref{fig:exp_spots}(b)].

\begin{figure}[htbp]
\centering
\begin{minipage}[t]{0.235\linewidth}
\includegraphics[width=\linewidth]{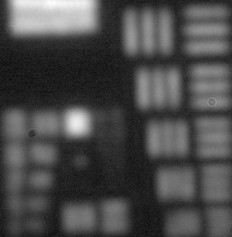}\\[0.2em]
\centering \small \textbf{(a)} Mean, $\gamma = 0.5$
\end{minipage}\hfill
\begin{minipage}[t]{0.235\linewidth}
\includegraphics[width=\linewidth]{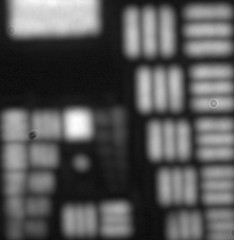}\\[0.2em]
\centering \small \textbf{(b)} M2, $\gamma = 0.3$
\end{minipage}\hfill
\begin{minipage}[t]{0.235\linewidth}
\includegraphics[width=\linewidth]{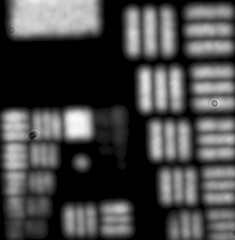}\\[0.2em]
\centering \small \textbf{(c)} M4, $\gamma = 0.25$
\end{minipage}\hfill
\begin{minipage}[t]{0.235\linewidth}
\includegraphics[width=\linewidth]{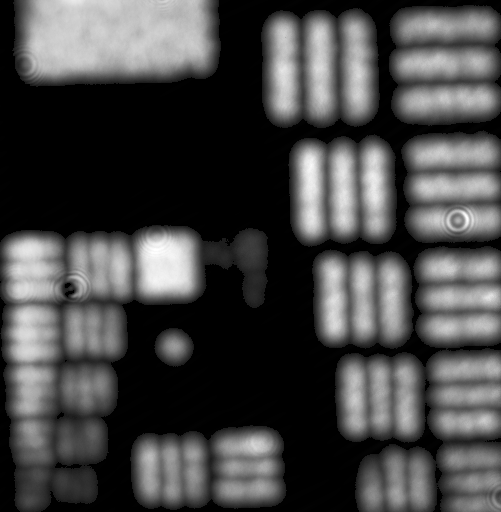}\\[0.2em]
\centering \small \textbf{(d)} M6, $\gamma = 0.2$
\end{minipage}
\caption{Experimental images of resolution chart groups 1 and 2 using sparse focal spot arrays. Images are gamma corrected for visibility. (a) First order mean image. (b) Second SOFI moment. (c) Fourth SOFI moment. (d) Sixth SOFI moment.}
\label{fig:exp_spots_images}
\end{figure}

\begin{figure}[htbp]
\centering
\begin{minipage}[t]{0.235\linewidth}
\includegraphics[width=\linewidth]{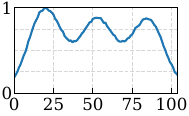}\\[0.2em]
\centering \small \textbf{(a)} Group 1 element 3,\\ $\eta=0.33$
\end{minipage}\hfill
\begin{minipage}[t]{0.235\linewidth}
\includegraphics[width=\linewidth]{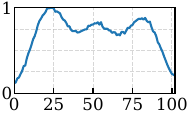}\\[0.2em]
\centering \small \textbf{(b)} Group 1 element 4,\\ $\eta=0.20$
\end{minipage}\hfill
\begin{minipage}[t]{0.235\linewidth}
\includegraphics[width=\linewidth]{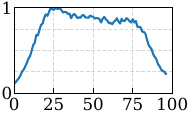}\\[0.2em]
\centering \small \textbf{(c)} Group 1 element 5,\\ $\eta=0.06$
\end{minipage}\hfill
\begin{minipage}[t]{0.235\linewidth}
\includegraphics[width=\linewidth]{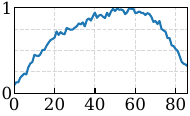}\\[0.2em]
\centering \small \textbf{(d)} Group 1 element 6,\\ $\eta=0$
\end{minipage}\\[1em]
\begin{minipage}[t]{0.235\linewidth}
\includegraphics[width=\linewidth]{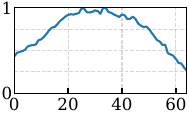}\\[0.2em]
\centering \small \textbf{(e)} Group 2 element 3,\\ $\eta=0$
\end{minipage}\hfill
\begin{minipage}[t]{0.235\linewidth}
\includegraphics[width=\linewidth]{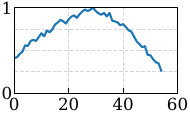}\\[0.2em]
\centering \small \textbf{(f)} Group 2 element 4,\\ $\eta=0$
\end{minipage}\hfill
\begin{minipage}[t]{0.235\linewidth}
\includegraphics[width=\linewidth]{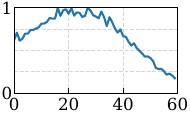}\\[0.2em]
\centering \small \textbf{(g)} Group 2 element 5,\\ $\eta=0$
\end{minipage}\hfill
\begin{minipage}[t]{0.235\linewidth}
\end{minipage}
\caption{Line cuts of various elements of the mean image obtained with sparse focal spot arrays without gamma adjustment, indicating the inferred image contrast value for each image.}
\label{fig:linecuts_mean_spots}
\end{figure}

\begin{figure}[htbp]
\centering
\begin{minipage}[t]{0.235\linewidth}
\includegraphics[width=\linewidth]{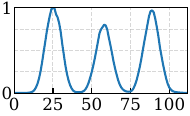}\\[0.2em]
\centering \small \textbf{(a)} Group 1 element 3,\\ $\eta=0.99$
\end{minipage}\hfill
\begin{minipage}[t]{0.235\linewidth}
\includegraphics[width=\linewidth]{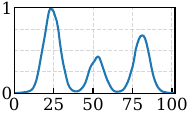}\\[0.2em]
\centering \small \textbf{(b)} Group 1 element 4,\\ $\eta=0.97$
\end{minipage}\hfill
\begin{minipage}[t]{0.235\linewidth}
\includegraphics[width=\linewidth]{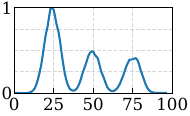}\\[0.2em]
\centering \small \textbf{(c)} Group 1 element 5,\\ $\eta=0.94$
\end{minipage}\hfill
\begin{minipage}[t]{0.235\linewidth}
\includegraphics[width=\linewidth]{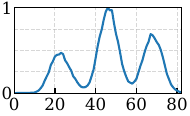}\\[0.2em]
\centering \small \textbf{(d)} Group 1 element 6,\\ $\eta=0.86$
\end{minipage}\\[1em]
\begin{minipage}[t]{0.235\linewidth}
\includegraphics[width=\linewidth]{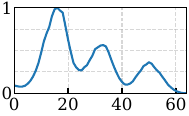}\\[0.2em]
\centering \small \textbf{(e)} Group 2 element 3,\\ $\eta=0.67$
\end{minipage}\hfill
\begin{minipage}[t]{0.235\linewidth}
\includegraphics[width=\linewidth]{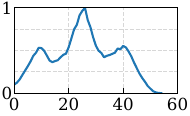}\\[0.2em]
\centering \small \textbf{(f)} Group 2 element 4,\\ $\eta=0.50$
\end{minipage}\hfill
\begin{minipage}[t]{0.235\linewidth}
\includegraphics[width=\linewidth]{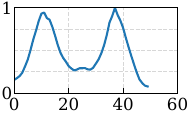}\\[0.2em]
\centering \small \textbf{(g)} Group 2 element 5,\\ $\eta=0$
\end{minipage}\hfill
\begin{minipage}[t]{0.235\linewidth}
\includegraphics[width=\linewidth]{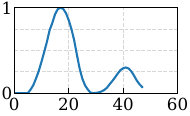}\\[0.2em]
\centering \small \textbf{(h)} Group 2 element 6,\\ $\eta=0$
\end{minipage}
\caption{Line cuts of various elements of the images obtained with a sparse focal spot array and the sixth SOFI moment with no gamma adjustment, showing measured image contrast value $\eta$ for Group 1 and Group 2 elements.}
\label{fig:linecuts_m6_spots}
\end{figure}

Reconstructed images are shown in Fig.~\ref{fig:exp_spots_images}. Line cuts of the raw reconstructed data without gamma adjustment are shown in Fig.~\ref{fig:linecuts_mean_spots} for the mean image and in Fig.~\ref{fig:linecuts_m6_spots} for the sixth SOFI moment. The mean image yields image contrast comparable to that produced using coherent Rayleigh speckle illunination. However, the sixth SOFI moment exhibits pronounced dips well past the Sparrow limit (element 6 of group 1 exhibits $\eta=0.86$). Bar structure is resolved into group 2, with element 4 showing $\eta=0.5$ and element 5 partially resolved. Furthermore, the outer bars are well defined in the line cut for group 2 element 5, and a detectable dip is evident in the line cut for group 2 element 6. This demonstrates a resolution enhancement of $2.24\times$ beyond the Rayleigh limit and $1.8\times$ beyond the Sparrow limit. This is roughly consistent with the theoretical $1/\sqrt{N}$ scaling, which predicts an improvement factor of $\sqrt{6} \approx 2.45$.

\section{Discussion}
Our theoretical and numerical modeling results confirm that first-order averaged intensity images obtained using coherent Rayleigh speckle illumination are the same as those obtained with incoherent Rayleigh speckle (Fig.~\ref{fig:speckle_mean}). This conclusion is in agreement with the results presented in Refs.~\cite{Lowenthal1970,Tur1982,GoodmanSpeckle,GoodmanStatOptics}. However, reconstruction of images of objects illuminated with coherent Rayleigh speckle in the small-speckle, delta-correlated limit using higher-order SOFI moments is equivalent to raising the first-order image to the power of the SOFI moment being used. In this situation, the image contrast at the Rayleigh resolution limit can be enhanced relative to conventional imaging (e.g., compare the experimental line cuts of the resolution chart's Group 1, elements 1-2 in Fig.~\ref{fig:linecuts_mean_rayleigh}(a,b) with those of Fig.~\ref{fig:linecuts_m6_rayleigh}(a,b)), but improved spatial resolution of objects with features closer together than the Sparrow limit does not occur (e.g., compare Fig.~\ref{fig:linecuts_mean_rayleigh}(d--g) with Fig.~\ref{fig:linecuts_m6_rayleigh}(d--g)). This conclusion is in agreement with the conclusions of Refs.~\cite{Pearlman2010} and \cite{Mouradian2011}, which were presented for improved imaging with $N$-photon detection, but exposes a limitation of several papers claiming sub-Rayleigh resolution with coherent Rayleigh speckle and higher-order SOFI moments \cite{Li2019,Wang2015,Oh2013}.

Our analysis indicates that the source of the failure to improve image resolution with coherent Rayleigh speckle is the interference of multiple coherent speckles under the Rayleigh resolution blur. The multiple speckles combine at the complex field level for coherent light and at the intensity level for incoherent light. The effects of combining multiple complex field amplitudes with random phases average out in the first-order intensity image. As a result, the first-order intensity image with coherent light is identical to the first-order intensity image with incoherent light, with resolution limited by the Rayleigh blur. We might expect that multiple speckles under the resolution blur would combine as fields with random phases and imaging of coherent speckle would reduce to the same form as imaging of incoherent speckle when averaged over many frames. However, Goodman \cite{GoodmanStatOptics} argues that speckle imaging is not ergodic and therefore averaging with temporal integrals does not necessarily give the same result as using ensemble averages. Therefore, we cannot, \emph{a priori}, expect that reconstructed images using coherent Rayleigh speckle will show the same behavior as those obtained using incoherent illumination. Indeed, for coherent light, the terms involving even-order powers of sines and cosines in the higher-order SOFI moments do not average out, leading to the lack of improved image resolution with coherent light compared to incoherent light (see Supplement 2 for further details).

We have shown, theoretically and experimentally, that improved resolution below the Sparrow limit is possible with coherent light if structured illumination that does not obey Rayleigh statistics is used. (For example, compare the reconstructions of the resolution chart's Group 1 element 6 in Fig.~\ref{fig:linecuts_mean_rayleigh}(d) and \ref{fig:linecuts_mean_spots}(d), at the Sparrow limit, with that of the same element in \ref{fig:linecuts_m6_spots}(d)). We have predicted and experimentally demonstrated improved resolution using a form of non-Rayleigh speckle based on raising the intensity of the Rayleigh speckle to a power higher than one, termed super-Rayleigh speckle \cite{Zhang2016}. Such speckle has the form of multiple isolated bright spots as opposed to the more uniform distribution of Rayleigh speckle. We show that if the illumination structure consists of sparse spots such that predominantly only a single spot falls under the diffraction blur, coherent interference is avoided and the higher-order SOFI moments yield resolution improvements analogous to incoherent light. 

The present analysis has not included a rigorous treatment of three important effects: random noise (e.g., detector read noise or photon shot noise), finite detector pixel size, and finite number of frames $N$. In several of our numerical and experimental images (e.g., Figs. \ref{fig:sofi_incoh_vs_coh} and \ref{fig:exp_spots_images}), image fluctuations due to finite frame number is apparent, particularly for higher-order SOFI moments. Inclusion of these effects in a comparison of imaging methods would be a valuable topic for future work.

\section{Summary}
We have shown through analytic theory, numerical modeling, and experimental verification that superresolution below the Sparrow limit cannot be obtained for non-luminous objects illuminated with structured beams containing speckles with Rayleigh statistics (such as laser light through ground glass) when processed with higher-order SOFI moments. We have demonstrated that superresolution can be achieved using structured illumination with non-Rayleigh statistics, notably super-Rayleigh speckle and sparse arrays of isolated focal spots where at most one spot falls within the resolution blur. Using sparse focal spot arrays, an experimental resolution improvement of $2.24\times$ beyond the Rayleigh limit was achieved, matching theoretical predictions.

\bibliography{references} 

\section*{Supplemental Material 1: Analytic theory for SOFI analysis with coherent speckle}

\setcounter{equation}{0}
\setcounter{figure}{0}
\setcounter{table}{0}
\setcounter{section}{1} 

\renewcommand{\thesection}{S\arabic{section}}
\renewcommand{\theequation}{\thesection.\arabic{equation}}
\renewcommand{\thefigure}{\thesection.\arabic{figure}}
\renewcommand{\thetable}{\thesection.\arabic{table}}

Here, we compare the second-order SOFI (i.e., variance) analysis of coherent and incoherent speckle-illuminated imaging (Eq.~\ref{eq:coherent_transport} and Eq.~\ref{eq:incoherent_transport}, respectively) in the limit of small speckles. For clarity, we assume unit magnification and restrict our analysis to a single spatial dimension. The image variance is given by $\text{Var}(J) = \langle (J - \langle J \rangle)^2 \rangle = \langle J^2 \rangle - \langle J \rangle^2$. We address the two terms of the variance sequentially.

\textbf{Definitions:}
\begin{itemize}
    \item $\langle \cdots \rangle$: ensemble average
    \item $u(x)$: speckle field on target
    \item $t(x)$: target reflectivity (or transmission)
    \item $I_t(x) = |u(x)|^2 |t(x)|^2$: intensity at $x$ immediately following transmission by the object
    \item $h(x_1-x)$: amplitude point spread function (PSF) of the imaging system
    \item $J(x_1)$: final image intensity
\end{itemize}

\subsection*{Coherent Speckle Imaging}

The image intensity for a coherent system is:
\begin{equation}
J_\text{coh}(x_1) = \int u(x)t(x)h(x_1-x)dx \cdot \int u^*(x')t^*(x')h^*(x_1-x')dx'
\end{equation}
To evaluate the second-order SOFI image, we compute the variance of $J_\text{coh}(x_1)$. Consider the second term of the variance, $\langle J_\text{coh} \rangle^2$. Commuting the ensemble average with the integrals yields:
\begin{equation}
\langle J_\text{coh}(x_1) \rangle = \iint \langle u(x)u^*(x') \rangle t(x)t^*(x') h(x_1-x) h^*(x_1-x') dx dx'
\end{equation}

In the limit of very small speckles, we approximate $\langle u(x)u^*(x') \rangle \cong \langle |u(x)|^2 \rangle \delta(x-x')$, giving:
\begin{equation}
\langle J_\text{coh}(x_1) \rangle = \int \langle |u(x)|^2 \rangle |t(x)|^2 |h(x_1-x)|^2 dx = \int \langle I_t(x) \rangle |h(x_1-x)|^2 dx
\end{equation}
Squaring this result provides the second term of the variance, which we designate as Term (a):
\begin{equation}
\langle J(x_1) \rangle^2_a = \left( \int \langle I_t(x) \rangle |h(x_1-x)|^2 dx \right)^2
\end{equation}

Next, consider the first term of the variance, $\langle J^2 \rangle$. Expanding the square gives four integrals:
\begin{equation}
\begin{aligned}
\langle J^2(x_1) \rangle &= \iiiint \langle u(x)u^*(x')u(x'')u^*(x''') \rangle t(x)t^*(x')t(x'')t^*(x''') \\
&\quad \times h(x_1-x)h^*(x_1-x')h(x_1-x'')h^*(x_1-x''') dx dx' dx'' dx'''
\end{aligned}
\end{equation}

Applying the Gaussian moment theorem for complex random variables \cite{mandel1995optical}:
\begin{equation}
\langle u(x)u^*(x')u(x'')u^*(x''') \rangle = \langle u(x)u^*(x') \rangle \langle u(x'')u^*(x''') \rangle + \langle u(x)u^*(x''') \rangle \langle u(x'')u^*(x') \rangle
\end{equation}

This splits $\langle J^2 \rangle$ into a sum of two components, designated (b) and (c). Using the small-speckle delta approximations for all field correlations:
\begin{equation}
\begin{aligned}
\langle u(x)u^*(x') \rangle &\cong \langle |u(x)|^2 \rangle \delta(x-x')
\end{aligned}
\end{equation}
and evaluating Term (b):
\begin{equation}
\begin{aligned}
\langle J_\text{coh}^2(x_1) \rangle_b &= \iiiint \langle |u(x)|^2 \rangle \delta(x-x') \langle |u(x'')|^2 \rangle \delta(x''-x''') \\
&\quad \times t(x)t^*(x')t(x'')t^*(x''') h(x_1-x)h^*(x_1-x')h(x_1-x'')h^*(x_1-x''') dx dx' dx'' dx''' \\
&= \int \langle |u(x)|^2 \rangle |t(x)|^2 |h(x_1-x)|^2 dx \cdot \int \langle |u(x'')|^2 \rangle |t(x'')|^2 |h(x_1-x'')|^2 dx'' \\
&= \left( \int \langle I_t(x) \rangle |h(x_1-x)|^2 dx \right)^2
\end{aligned}
\end{equation}

Term (c) is identical to term (b) up to a permutation of indices and so is identical. Combining these terms yields the variance for coherent imaging:
\begin{equation}
\begin{aligned}
\text{Var}(J_\text{coh}(x_1)) &= \langle J_\text{coh}^2(x_1) \rangle_b + \langle J_\text{coh}^2(x_1) \rangle_c - \langle J_\text{coh}(x_1) \rangle^2_a \\
&= 2 \left( \int \langle I_t(x) \rangle |h(x_1-x)|^2 dx \right)^2 - \left( \int \langle I_t(x) \rangle |h(x_1-x)|^2 dx \right)^2 \\
&= \left( \int \langle I_t(x) \rangle |h(x_1-x)|^2 dx \right)^2
\end{aligned}
\end{equation}

Thus, the variance for coherent speckle imaging yields the square of the conventional incoherent image. This enhances contrast but does not improve spatial resolution. Higher-order moments will similarly scale as the incoherent image raised to higher powers.

\subsection*{Incoherent Speckle Imaging}

Next, we consider incoherent speckle imaging (e.g., speckle illumination on a fluorescent object). The image formation for a single speckle realization is:
\begin{equation}
J_\text{incoh}(x_1) = \int |u(x)|^2 |t(x)|^2 |h(x_1-x)|^2 dx
\end{equation}

Taking the ensemble average over all speckle distributions:
\begin{equation}
\langle J_\text{incoh}(x_1) \rangle = \int \langle |u(x)|^2 \rangle |t(x)|^2 |h(x_1-x)|^2 dx = \int \langle I_t(x) \rangle |h(x_1-x)|^2 dx
\end{equation}
Squaring this provides the second term of the variance, designated Term (a):
\begin{equation}
\langle J_\text{incoh}(x_1) \rangle^2_a = \left( \int \langle I_t(x) \rangle |h(x_1-x)|^2 dx \right)^2
\end{equation}

To find the first term of the variance, $\langle J_\text{incoh}^2 \rangle$, we expand:
\begin{equation}
\langle J_\text{incoh}^2(x_1) \rangle = \iint \langle |u(x)|^2 |u(x')|^2 \rangle |t(x)|^2 |t(x')|^2 |h(x_1-x)|^2 |h(x_1-x')|^2 dx dx'
\end{equation}

For Gaussian random intensity variables \cite{mandel1995optical}:
\begin{equation}
\langle |u(x)|^2 |u(x')|^2 \rangle = \langle |u(x)|^2 \rangle \langle |u(x')|^2 \rangle + \langle |u(x)|^2 \rangle^2 \delta(x-x')
\end{equation}

Substituting this into $\langle J_\text{incoh}^2 \rangle$ separates the integral into a sum of two terms:
\begin{equation}
\begin{aligned}
\text{Term (b)}: &\quad \iint \langle |u(x)|^2 \rangle \langle |u(x')|^2 \rangle |t(x)|^2 |t(x')|^2 |h(x_1-x)|^2 |h(x_1-x')|^2 dx dx' \\
&= \left( \int \langle I_t(x) \rangle |h(x_1-x)|^2 dx \right)^2
\end{aligned}
\end{equation}

\begin{equation}
\begin{aligned}
\text{Term (c)}: &\quad \iint \langle |u(x)|^2 \rangle^2 \delta(x-x') |t(x)|^2 |t(x')|^2 |h(x_1-x)|^2 |h(x_1-x')|^2 dx dx' \\
&= \int \langle |u(x)|^2 \rangle^2 |t(x)|^4 |h(x_1-x)|^4 dx = \int \langle I_t(x) \rangle^2 |h(x_1-x)|^4 dx
\end{aligned}
\end{equation}

Combining terms (a), (b), and (c) yields the variance for incoherent imaging:
\begin{equation}
\begin{aligned}
\text{Var}(J_\text{incoh}(x_1)) &= \text{Term (b)} + \text{Term (c)} - \text{Term (a)} \\
&= \int \langle I_t(x) \rangle^2 |h(x_1-x)|^4 dx
\end{aligned}
\end{equation}

Here, the point spread function is raised to the fourth power, resulting in improved spatial resolution. For higher-order SOFI moments, the PSF will be raised to correspondingly higher powers.

\subsection*{Summary}

Summarizing the above results for second-order SOFI:

\textbf{Coherent:} 
\begin{equation}
J_\text{coh}^{(2)}(x_1) = \text{Var}(J_\text{coh}(x_1)) = \left( \int \langle I_t(x) \rangle |h(x_1-x)|^2 dx \right)^2
\end{equation}

\textbf{Incoherent:} 
\begin{equation}
J_\text{incoh}^{(2)}(x_1) = \text{Var}(J_\text{incoh}(x_1)) = \int \langle I_t(x) \rangle^2 |h(x_1-x)|^4 dx
\end{equation}

\section*{Supplemental Material 2. Effect of multiple small speckles within the resolution blur}

\setcounter{equation}{0}
\setcounter{figure}{0}
\setcounter{table}{0}
\setcounter{section}{2} 

In this section we address the effects of incoherent vs coherent image transport with Rayleigh speckle in the regime in which the coherence length is small compared to the width of the PSF. This regime is referred to as ``point speckle'' or ``delta-correlated speckle'' in the literature. Our starting point for this analysis is Eq.~\ref{eq:incoherent_transport} for a single frame of incoherent imaging and Eq.~\ref{eq:coherent_transport} for a single frame of coherent imaging.

\begin{figure}[htbp]
\centering
\includegraphics[width=0.8\linewidth]{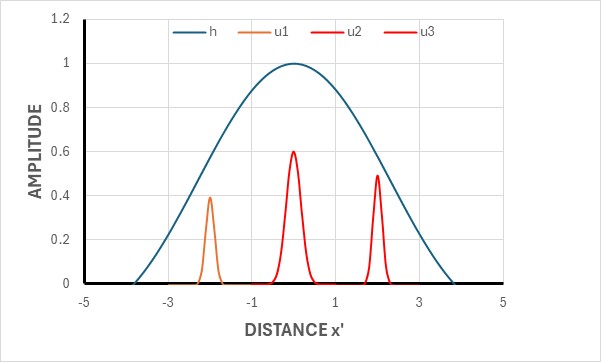}
\caption{Conceptual illustration of field PSF h along with three small speckles u(x')}
\label{fig:Supp_PSFplot}
\end{figure}

The situation of interest is illustrated in Fig.~\ref{fig:Supp_PSFplot}, in which we show schematically 3 speckles along with a wider field PSF referenced to the object plane.

\begin{figure}[htbp]
\centering
\begin{minipage}[t]{0.4\linewidth}
\raggedright \textbf{(a)}\\[0.2em]
\includegraphics[width=0.8\linewidth]{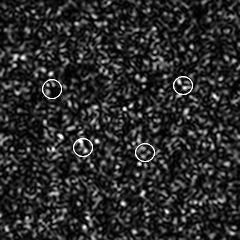}
\end{minipage}\hfill
\begin{minipage}[t]{0.4\linewidth}
\raggedright \textbf{(b)}\\[0.2em]
\includegraphics[width=0.8\linewidth]{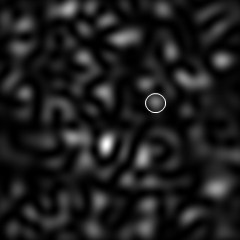}
\end{minipage}
\caption{(a) Rayleigh distributed speckle in the object plane along with representations of the PSF of the imaging lens as used in the numerical calculations. (b) Distributions in the image plane showing that the multiple speckles within a resolution blur as shown in a are rendered as a single blur in the image plane.}
\label{fig:Supp_speckle}
\end{figure}

In order to relate this model to the numerical calculations presented in the main section of the paper we show a representation of the speckle in a single frame representation used in the calculations in Fig.~\ref{fig:Supp_speckle}(a) along with several displays of the PSF of the imaging lens (white circles) referenced to the object plane. It can be seen that several speckles are generally included within a resolution blur. Shown in Fig.~\ref{fig:Supp_speckle}(b) is the distribution in the image plane along with the PSF. Here, as expected, the multiple speckles of Fig.~\ref{fig:Supp_speckle}(a) within a resolution blur have been imaged as a single unresolved spot.

When the width of a speckle is sufficiently small compared to the width of the PSF, the PSF can be evaluated at the peak of the speckle and brought outside of the convolution integral. For incoherent imaging Eq.~\ref{eq:incoherent_transport} becomes:

\begin{equation}
J_\text{inc}(x) = \sum_i |h(x-x_i)|^2 W_i
\label{eq:S2_Jinc}
\end{equation}
where $W_i = \int_{x_i-\delta}^{x_i+\delta} dx' I(x') |t(x')|^2$ is the product of the intensity of speckle $i$ and the mask transmission integrated over the extent $\delta$ of speckle $i$, centered at $x_i$. When averaged over the ensemble of $N$ frames Eq.~\ref{eq:S2_Jinc} becomes:

\begin{equation}
\langle J_\text{inc}(x) \rangle = \sum_i |h(x-x_i)|^2 \langle W_i \rangle
\label{eq:S2_J2incavg}
\end{equation}

The corresponding quantity for a single frame with coherent imaging is:

\begin{equation}
J_\text{coh}(x) = \sum_{i,j} h(x-x_i)h^*(x-x_j)E_i E^*_j
\label{eq:S2_Jcoh}
\end{equation}
where $E_i = \int_{x_i-\delta}^{x_i+\delta} dx' u(x')t(x') = \tilde{u}_i e^{i\phi_i}$ is the product of the complex field of speckle $i$ and the mask transmission integrated over the extent of speckle $i$. Here we explicitly separate the phase $\phi_i$ from the real amplitude $\tilde{u}_i$. Eq.~\ref{eq:S2_Jcoh} can be written as:

\begin{equation}
J_\text{coh}(x) = \sum_i |h(x-x_i)|^2 W_i + \sum_{i \neq j} h(x-x_i)h^*(x-x_j) \tilde{u}_i \tilde{u}_j e^{i(\phi_i-\phi_j)}
\label{eq:S2_Jcohexpand}
\end{equation}

Averaging over the ensemble of $N$ frames gives:
\begin{equation}
\begin{aligned}
\langle J_\text{coh}(x) \rangle &= \sum_i |h(x-x_i)|^2 \langle W_i \rangle + \sum_{i \neq j} h(x-x_i)h^*(x-x_j) \langle \tilde{u}_i \tilde{u}_j e^{i(\phi_i-\phi_j)} \rangle \\
&= \sum_i |h(x-x_i)|^2 \langle W_i \rangle + \sum_{i \neq j} h(x-x_i)h^*(x-x_j) \langle \tilde{u}_i \tilde{u}_j \cos(\phi_i-\phi_j) \rangle
\label{eq:S2_avgJcoh}
\end{aligned}
\end{equation}

For Rayleigh speckle, the amplitudes and phases of the speckles are statistically independent and Eq.~\ref{eq:S2_avgJcoh} becomes:
\begin{equation}
\langle J_\text{coh}(x) \rangle = \sum_i |h(x-x_i)|^2 \langle W_i \rangle + \sum_{i \neq j} h(x-x_i)h^*(x-x_j) \langle \tilde{u}_i \tilde{u}_j  \rangle \langle \cos(\phi_i-\phi_j) \rangle
\label{eq:S2_Jcohindep}
\end{equation}

For Rayleigh speckle averaged over a sufficiently large number of frames, the average value of the cosine in Eq.~\ref{eq:S2_Jcohindep} will become negligibly small. As a result, the first-order coherent image averaged over the ensemble of frames is the same as the incoherent image in the limit of small Rayleigh-distributed speckle as demonstrated in the numerical calculations given in the body of the paper. However, the higher-order SOFI moments of Eq.~\ref{eq:S2_Jcohexpand} will involve even powers of the cosine terms and these terms will not vanish. As a result, the coherent and incoherent images will not, in general, be identical for the higher order SOFI moments, in agreement with the results presented here but in conflict with some claims presented in the literature. When there is only a single spot (or speckle) under the resolution blur, the sum in Eq.~\ref{eq:S2_Jcohindep} contains only one term and the cross terms are nonexistent. As a result, the coherent result of Eq.~\ref{eq:S2_Jcohindep} becomes equal to the incoherent result of Eq.~\ref{eq:S2_J2incavg}. For this situation, the reconstructed coherent image provides the same enhancement of resolution as the reconstructed incoherent image in all SOFI moments.

\begin{backmatter}
\bmsection{Funding}
Office of Naval Research.

\bmsection{Acknowledgment}
The authors acknowledge helpful discussions and technical support from colleagues in the Optical Sciences Division at the U.S. Naval Research Laboratory. The authors used Gemini 3.1 Pro to assist in generating the Python script used for calculating phase-holograms for numerical modeling and for the Spatial Light Modulator (SLM). The final code was reviewed, validated, and tested by the authors, who maintain full accountability for the research methodology and results.

\bmsection{Disclosures}
The authors declare no conflicts of interest.

\bmsection{Data Availability Statement}
Data underlying the results presented in this paper are not publicly available at this time but may be obtained from the authors upon reasonable request.

\bmsection{Supplemental Document}
See Supplement 1 for an analytical comparison of the second-order SOFI moment for coherent and incoherent speckle illumination. See Supplement 2 for an analytical analysis of speckle interference within the resolution blur.
\end{backmatter}

\end{document}